\documentclass{aastex701}

\usepackage{comment}

\begin{document}

\title{A Comparative Study of Machine Learning Approaches for Transient Detection in Roman Space Telescope Simulations}

\author[orcid=0000-0002-3724-7694,sname='Bharath Nagam']{B.C. Nagam}
\affiliation{Minnesota Institute for Astrophysics, University of Minnesota, 116 Church St SE, Minneapolis, MN 55455, USA}
\email[show]{bnagam@umn.edu}

\author[orcid=0000-0003-3142-997X,sname='Pat Kelly']{P.L. Kelly}
\affiliation{Minnesota Institute for Astrophysics, University of Minnesota, 116 Church St SE, Minneapolis, MN 55455, USA}
\email[show]{plkelly@umn.edu}

\author[orcid=0000-0003-2764-7093, sname='Masao Sako']{M.\ Sako}
\affiliation{Department of Physics and Astronomy, University of Pennsylvania, 209 South 33rd Street, Philadelphia, PA 19104, USA}
\affiliation{Kavli IPMU (WPI), UTIAS, The University of Tokyo, Kashiwa, Chiba 277-8583, Japan}
\email[]{}

\author[orcid=0000-0002-0476-4206, sname='R Hounsell']{R.\ Hounsell}
\affiliation{University of Maryland, Baltimore County, Baltimore, MD 21250, USA}
\affiliation{NASA GSFC, 8800 Greenbelt Rd, Greenbelt, MD 20771, USA}
\email[]{}

\author[orcid=0000-0003-0183-451X, sname='L Aldoroty']{L.\ Aldoroty}
\affiliation{University of Maryland, Baltimore County, Baltimore, MD 21250, USA}
\affiliation{NASA GSFC, 8800 Greenbelt Rd, Greenbelt, MD 20771, USA}
\email[]{}

\author[orcid=0000-0002-1873-8973, sname='B M Rose']{B. M.\ Rose}
\affiliation{Department of Physics and Astronomy, Baylor University, One Bear Place \#97316, Waco, TX 76798-7316, USA}
\email[]{}

\author[orcid=0000-0001-7266-930X, sname='N Suzuki']{N. Suzuki}
\affiliation{ Physics Division, Lawrence Berkeley National Laboratory, 1 Cyclotron Road, Berkeley, CA 94720, USA}
\affiliation{ Kavli Institute for the Physics and Mathematics of the Universe, University of Tokyo, Kashiwa 277-8583, Japan}
\email[]{}

\author[orcid=0000-0002-4934-5849, sname='D Scolnic']{D.\ Scolnic}
\affiliation{Department of Physics, Duke University, Durham, NC 27708, USA}
\email[]{}

\author[orcid=0000-0001-5402-4647, sname='D Rubin']{D.\ Rubin}
\affiliation{Department of Physics and Astronomy, University of Hawai{\textquoteleft}i at Mānoa, 2500 Campus Rd, Honolulu, HI 96822, USA}
\email[]{}

\author[orcid=0000-0001-8791-7273, sname='K Anumba']{K.\ Anumba}
\affiliation{Department of Physics, Duke University, Durham, NC 27708, USA}
\email[]{}

\collaboration{all}{The Roman Supernova Project Infrastructure Team}

\begin{abstract}

The data volumes expected from the Nancy Grace
Roman Space Telescope make automated transient classification essential.
We present a two-stage pipeline for Roman difference images: a $3\sigma$
peak finder followed by a neural-network classifier ensemble trained on
point sources added to difference images. Of 2231 synthetic transients injected into held-out difference images, the peak finder recovers
$74.5\%$, with completeness rising from $\sim32\%$ at R062 magnitude
$m\sim25.8$ to $\gtrsim97\%$ at $m\sim25.0$. We test six networks spanning
convolutional (DenseNet-169, ResNeXt-50, RegNetY-016, EfficientNet-B0),
hybrid (ConvNeXt-Tiny), and transformer-based
(DeiT-Tiny) designs. Their Area Under the ROC curve (AUROC) ranges from $0.916$ to $0.956$. Three ensembles (four members per network), combining
all six (`Ensemble-1'), the two best, DenseNet-169 and EfficientNet-B0 (`Ensemble-2'), and these two plus ResNeXt-50 (`Ensemble-3'), reach AUROC $0.960$--$0.962$. At $90\%$ true-positive (TP) recovery, the ensembles reduce false positives (FPs) by up to $31\%$ relative to the best single network, and at $75\%$ and $50\%$ recovery, Ensemble-2 reaches FP/TP $= 0.47$ and $0.28$, versus $0.53$ and $0.31$ for Ensemble-1, using 8 models instead of 24. When the transients are injected into the science images before subtraction, at random positions or on host galaxies, the classifiers perform at least as well (Ensemble-2 AUROC $0.966$ and $0.958$). Retraining on such sources lowers the false-positive rate at $75\%$ completeness from $\sim2\%$ to $0.6\%$, or $0.2\%$ when the science and reference images are added as
input. These results identify Ensemble-2 as the most robust configuration
for automated Roman transient classification, providing a strong foundation
ahead of first light.

\end{abstract}

\section{Introduction} 

The next decade of time-domain astronomy will be defined by wide-field survey facilities 
capable of imaging billions of sources across the sky with unprecedented cadence and depth. 
Among these, the Nancy Grace Roman Space Telescope \citep{Spergel-WFIRST}, whose Wide Field Instrument (WFI) provides a  
$0.281\ \mathrm{deg}^2$ field of view and infrared sensitivity, is expected to discover 
millions of transient events ($z \lesssim 3$), including Type Ia supernovae, kilonovae, and stellar 
variability across cosmological distances. Roman's Wide Field Instrument is expected to downlink approximately 11\,TB of compressed 
data per day \citep{roman_stsci_data} and poses a fundamental challenge for transient detection pipelines, which 
must reliably separate astrophysical transients from image artifacts and false positives (FP)
in difference images \citep{aldoroty2025phrosty} at high speed and with minimal human intervention.

Machine learning has emerged as a powerful tool for automated transient
classification in wide-field imaging surveys. Early work demonstrated that traditional machine learning methods, such as random forests 
and boosted decision trees, could effectively distinguish real transients from bogus 
detections in difference images \citep[e.g.,][]{Bloom_2012, Brink_2013, lochner2016photometric}. A random forest builds many independent decision trees on random subsets of the training data and aggregates their votes, making it robust to noise. Boosted decision trees, by contrast, train trees sequentially, with each tree correcting the errors of the previous one, yielding a strong classifier from many weak learners, which are models that perform only slightly better than random guessing but become powerful when combined. The introduction of 
convolutional neural networks (CNNs; \citealp{CNN_intro}) marked a significant step forward, with 
\citet{Cabrera-Vives_2017} demonstrating that rotation-invariant CNNs could achieve 
superior real-bogus classification performance, a result subsequently confirmed across multiple survey datasets including ZTF \citep{Duev_2019, Carrasco-Davis_2021} and DES \citep{Acero-CNN-transients-1}.
These classifiers were, however, developed for ground-based optical surveys. Roman will find
many tens of thousands of transients of many different kinds, from Type Ia supernovae for
cosmology to rarer and faster events such as kilonovae, in space-based difference
images whose point spread function, noise properties, and artifact population differ from those
of existing surveys. Classifiers suited to these data must therefore be built and benchmarked
before the survey data arrive in volume, so that they can operate at scale from the start of
science operations. Simulated Roman difference images \citep{aldoroty2025phrosty} make such a
benchmark possible now, and providing one is the aim of the present work.

More recently, the rapid progress of deep learning architectures in computer vision has 
introduced a broader landscape of models beyond classical CNNs. Residual and densely 
connected networks such as ResNeXt \citep{Xie2017} and DenseNet \citep{huang2017densely} 
improved gradient flow and feature reuse, while architectures such as RegNet 
\citep{Radosavovic_2020_CVPR} and EfficientNet \citep{pmlr-v97-tan19a} introduced principled scaling 
strategies to balance accuracy and computational cost. More recently still, the success 
of the Vision Transformer \citep[ViT;][]{dosovitskiy2020image, Inada-CNN-transients-2} and its data-efficient variant, 
the Data-efficient Image Transformer \citep[DeiT;][]{touvron2021training}, has demonstrated that 
attention-based architectures can match or surpass convolutional networks on image 
classification tasks without relying on large-scale pretraining. Hybrid architectures 
such as ConvNeXt \citep{liu2022convnet} have further bridged the gap between convolutional and 
transformer-based designs by incorporating transformer-inspired design choices into a 
purely convolutional framework. Despite these advances, a systematic comparison of these 
architectural families in the context of astronomical transient detection remains absent 
from the literature, and it is unclear which class of model is best suited to the 
specific challenges of difference image analysis.

We present a comparative study of 
six deep learning architectures spanning three architectural paradigms, purely 
convolutional networks (DenseNet, ResNeXt, RegNet, and EfficientNet), a hybrid 
convolutional-transformer network (ConvNeXt), and a purely transformer-based network 
(DeiT), trained and evaluated on simulated Roman difference images.   We compare the networks individually and in ensembles, ranging from the strongest few convolutional networks to the full set spanning all three paradigms, to test whether diversity across network types reduces false positives at fixed true-positive recovery levels.
In Sect.~\ref{sec:data} we describe the Roman difference image simulations 
used for training and evaluation. Sect.~\ref{sec:models} presents the six architectures and our training procedure is explained in Sect.~\ref{sec:methodology}. Our results and benchmark comparisons are reported in Sect.~\ref{sec:Results}, and we discuss our conclusions in 
Sect.~\ref{sec:conclusion}.

\section{Data}
\label{sec:data}

The data used in this work are difference images derived from the OpenUniverse2024 \citep{team2025openuniverse2024} simulated Roman High-Latitude Time Domain Survey (HLTDS), observed with the Roman Wide Field Instrument (WFI; \citealp{wfi-schlieder2024survey}) in the R062 filter with an exposure time of 161 s. This exposure time is set by the observing sequence adopted for the OpenUniverse2024 simulations, which predates the finalised HLTDS design; the Core Community Survey now specifies 60 s exposures in this filter (F062 in the Roman filter nomenclature; R062 in OpenUniverse2024) for the wide imaging tier \citep{roman_hltds_docs}. We restrict this study to a single filter so that differences in classifier performance can be attributed to the network architectures rather than to changes in PSF, sampling, and noise properties between filters. We chose R062 because it is the bluest WFI broadband filter and therefore has the narrowest, most undersampled PSF (FWHM of about 0.5 pixels; see below). In this regime, real point sources are hardest to tell apart from single-pixel artifacts such as hot pixels and cosmic rays, which makes it a demanding test case for the classifiers. Extending the training and evaluation to the other WFI filters is left to future work. These simulations provide synthetic images as they would be observed by the Nancy Grace Roman Space Telescope's Wide Field Instrument, incorporating astrophysical sources, instrumental effects (see OpenUniverse2024 for full details), and the observing strategy for the HLTDS as planned in \citet{rose2025hourglass}. We produced the difference images using the \texttt{phrosty} pipeline \citep{aldoroty2025phrosty}, which implements a GPU-accelerated version of the Saccadic Fast Fourier Transform (SFFT) method \citep{hu2022image, SFFT2} for image subtraction. The SFFT algorithm employs a flexible delta basis function that can accommodate Roman's spatially varying point-spread function, making it well suited for difference imaging analysis with undersampled, wide-field data. For each field, \texttt{phrosty} subtracts a single-epoch template (reference) image from a science image to isolate variable and transient flux. The Roman WFI has a pixel scale of 0.11~arcsec~pixel$^{-1}$ \citep{roman_wfi_quickref}, and the optical PSF in R062 has a FWHM of 0.058~arcsec ($\sim$0.5~pixels; \citealp{roman_wfi_technical}), so the PSF is strongly undersampled. The PSF model used for injection in this work has an effective FWHM of $\sim$2.5~pixels after pixel blurring. We used nine difference images for training data generation and reserved five additional difference images, not seen during training, for the injection-recovery evaluation described in Sect.~\ref{sec:Results}. For the two test set-ups in which sources are injected before subtraction (Sect.~\ref{sec:Results}), we additionally re-ran \texttt{phrosty} on the same five science--template pairs after injecting sources into the science images, once at random positions and once on host galaxies, producing two further sets of five difference images.

\section{Models}
\label{sec:models}

We evaluate six deep learning architectures spanning three broad families of models: purely convolutional networks, hybrid convolutional-transformer networks, and purely transformer-based networks. These six models, namely DenseNet, ResNeXt, RegNet, EfficientNet, ConvNeXt, and DeiT, were selected to provide broad coverage of the design space of modern image classifiers, ranging from established convolutional baselines to more recent transformer-based approaches, while remaining computationally tractable for our dataset size. All models receive only the difference image as input, with the science and reference images excluded. The training positives are injected directly into the difference images (Sect.~\ref{sub:psf_injection}), so the corresponding science and reference cutouts contain no transient and cannot be used as input. In Sect.~\ref{sec:presub_training} we inject sources into the science images before subtraction and test the science and reference images as additional input channels. Below we describe each architecture in turn.

\subsection{Purely Convolutional Networks}

\subsubsection{DenseNet}
Introduced by \citet{huang2017densely}, this architecture establishes dense connectivity 
between layers, where each layer receives feature maps from all preceding layers as input. 
This design encourages feature reuse, strengthens gradient flow during backpropagation, 
and substantially reduces the number of trainable parameters compared to conventional 
deep networks. The architecture is organized into dense blocks, separated by transition 
layers that perform downsampling via convolution and average pooling.

\subsubsection{ResNeXt}
Building on the residual network paradigm \citep{He_2016_CVPR}, \citet{Xie2017} introduce 
a third dimension of network design called cardinality, defined as the number of 
independent parallel transformation paths within each residual block. By aggregating 
a set of transformations of the same topology, this approach achieves improved 
representational power over standard ResNets without a proportional increase in 
computational complexity. This aggregated residual transformation strategy has been 
shown to generalize well across a variety of image classification tasks.

\subsubsection{RegNet}
Rather than hand-designing individual architectures, \citet{Radosavovic_2020_CVPR} define 
a structured design space and identify simple, quantized linear scaling rules that 
produce well-performing networks across a range of computational budgets. The width, 
depth, and group width of the network are parameterized and optimized to yield a family 
of models with favorable accuracy-to-compute trade-offs. This makes RegNet particularly 
attractive for applications where inference efficiency is a consideration.

\subsubsection{EfficientNet}
A compound scaling method that uniformly scales network depth, width, and input 
resolution is the central contribution of \citet{pmlr-v97-tan19a}. By co-scaling all 
three dimensions using a fixed set of coefficients derived from a neural architecture 
search, this approach achieves state-of-the-art accuracy at significantly reduced 
parameter counts compared to networks scaled along a single dimension. The base 
architecture employs mobile inverted bottleneck convolution (MBConv) blocks as its 
primary building unit.

\subsection{Hybrid Convolutional-Transformer Networks}

\subsubsection{ConvNeXt}
ConvNeXt \citep{liu2022convnet} modernizes the standard ResNet architecture by
incorporating design choices inspired by the success of Vision Transformers,
including larger kernel sizes, depthwise separable convolutions, inverted bottleneck
blocks, and layer normalization in place of batch normalization. Despite this
transformer-inspired design, ConvNeXt remains architecturally purely convolutional,
borrowing only these design principles rather than an explicit attention mechanism
from transformer-based models. This design closes the performance gap between CNNs and
transformer-based models on standard image benchmarks, serving as a natural bridge
between the two architectural families. Its inductive biases toward local feature
extraction make it well suited to the morphological patterns present in astronomical
difference images.

\subsection{Purely Transformer-Based Networks}

\subsubsection{DeiT}
The Vision Transformer \citep[ViT;][]{dosovitskiy2020image} reformulates image 
classification as a sequence modeling problem by dividing the input image into a grid 
of non-overlapping patches and processing them as token sequences through a series of 
multi-head self-attention layers. \citet{touvron2021training} extend this framework with 
a knowledge distillation strategy using a teacher-student training scheme, enabling 
strong performance even when trained on moderately sized datasets, addressing ViT's 
reliance on large-scale pretraining. The use of global self-attention allows DeiT to 
capture long-range dependencies across the full image, which may be advantageous for 
detecting subtle morphological differences between real transients and image artifacts 
in difference imaging.

\section{Methodology}
\label{sec:methodology}

\subsection{Data Representation}

\begin{figure}
    \centering
    \includegraphics[width=\columnwidth]{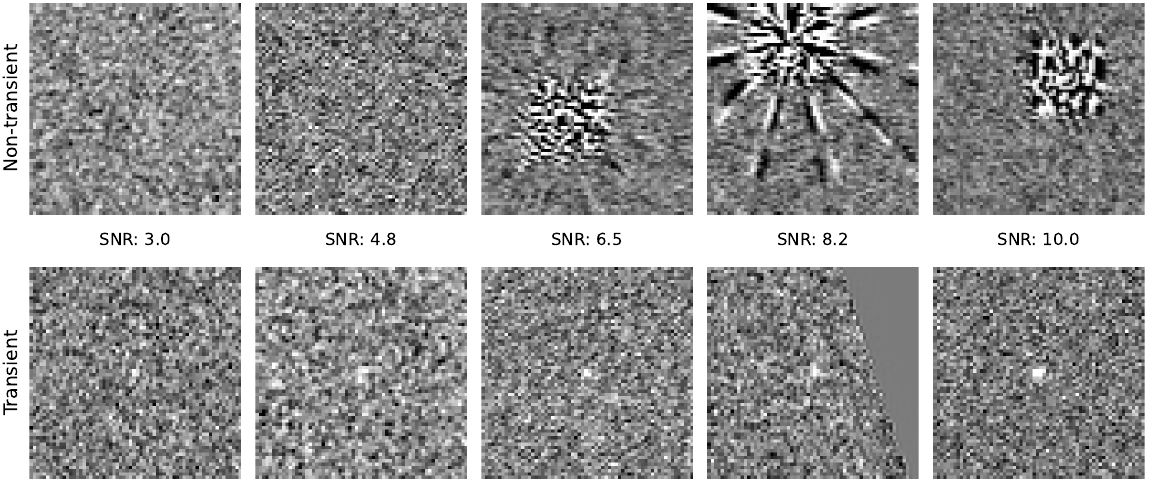}
    \caption{
    Sample of non-transient and transient training data.
    Top row: First two images show the background negatives and the next three show the hard negatives from real peaks.
    Bottom row: Transient training images with aperture-photometry SNR values (circular aperture of radius $0.6731\times\mathrm{FWHM}$, background from a concentric annulus) of 3.0, 4.8, 6.5, 8.2, and 10.0 (left to right).}
    \label{fig:sample_cutouts}
\end{figure}

The training dataset was constructed from the nine difference images described in Sect.~\ref{sec:data}. Astrophysical transients were represented by injecting Roman PSF sources at known positions across the field at local signal-to-noise ratios in the range [3,10], providing ground-truth labels for the positive class. These injections are generic unresolved point sources and do not model any specific transient class such as supernovae or gamma-ray bursts. The classifier is therefore intended as a class-agnostic real/bogus filter, with classification deferred to downstream analysis. Two complementary sets of non-transient examples were drawn directly from the same difference images, without any additional simulation (Sect.~\ref{subsec:negative_samples}): \textit{hard negatives}, the local maxima detected above a $3\sigma$ threshold, which comprise subtraction residuals of stars and galaxies, noise fluctuations, and other image artifacts; and \textit{background negatives}, cutouts centered on randomly selected low-flux positions, which represent empty sky. Once the transient and non-transient sources were defined, $64 \times 64$-pixel cutouts were extracted centered on each source position, corresponding to approximately $7'' \times 7''$ on the sky. All injected transients are treated as \textit{real} and all other detections as \textit{bogus}; the full dataset comprises 46{,}337 stamps in total (3499 real and 42{,}838 bogus), a real-to-bogus ratio of approximately 1:12. Fig.~\ref{fig:sample_cutouts} shows representative examples from each class.

\subsection{Train, Validation, and Test Sets}

We separated the assembled dataset into training, validation, and test subsets in a proportion of 80:10:10 using a fixed random seed. We applied class-by-class stratification to preserve the positive-to-negative ratio across all three sets. The training set was used by the algorithm to learn directly how to recognise the different labelled data. The validation set was utilised indirectly to guide early stopping and model selection, aiming to quantify the level of generalisation. Finally, the test set, which was entirely independent and withheld throughout training, served to evaluate the algorithm's classification performance, as these data had not been previously exposed to the model, either directly or indirectly. This test set is drawn from the same nine difference images and the same injection procedure as the training data. We therefore evaluate the pipeline additionally on five difference images that were not used at any stage of training (Sect.~\ref{sec:Results}), with three injection set-ups used only for testing: sources injected on blank sky directly into the difference images, as for the training positives (Sect.~\ref{sub:psf_injection}), and, to test more realistic conditions, sources injected into the science images before image subtraction, either at random positions or on host galaxies (Sect.~\ref{sec:host_injection}).

All cutouts underwent a two-stage normalization procedure. First, Z-scale normalization \citep{zscale_tody} was applied to the full difference image prior to cutout extraction, projecting the bulk of the pixel value distribution linearly to $[0, 1]$ while suppressing the influence of bright outliers. At training time, Z-scale normalization was applied a second time to each loaded cutout, followed by min-max rescaling to $[0, 1]$. This double normalization was applied identically to all classes, ensuring a consistent representation at the network input.

\subsection{Positive Samples: PSF Injection}
\label{sub:psf_injection}

    Synthetic transient sources were created by injecting a pre-computed Roman PSF into each of the nine difference images used for training. Candidate injection sites were drawn uniformly at random from the valid image footprint. We required that the local $64 \times 64$ patch had at least 95\% of its pixels finite and non-zero and was free of zero-padding and masked borders. We additionally required that the standard deviation of the patch exceeded 1\% of the global image standard deviation, which served to reject flat border regions carrying no real image noise. Accepted positions were further required to lie at least 50 pixels from each other to prevent overlapping injections, and at least 80 pixels from a set of 50 local maxima above the 95th flux percentile of the image (the first 50 found in raster order, at least 64 pixels apart). This exclusion covers only a small part of each image, so injection sites are not, in general, kept away from real sources. Residual flux from imperfectly subtracted stars or galaxies may nevertheless lie close to an injection site. Such a residual can bias both the aperture flux and the background estimated from the annulus, so the achieved SNR differs from the target value, and it adds a second structure to the cutout that the classifier must handle. Because most of each field is blank sky, such cases are expected to make up only a small fraction of the injections. The PSFs were added directly to the difference images, i.e.\ after image subtraction, rather than to the science images before subtraction. We refer to the classifiers trained on this set as $M_\mathrm{D}^\mathrm{post}$ (difference-image input, sources injected after subtraction); a second training set, with sources injected into the science images before subtraction, is described in Sect.~\ref{sec:presub_training}.

The amplitude of each injected PSF was iteratively scaled so that the achieved aperture signal-to-noise ratio (SNR) matched a target value drawn from a uniform grid spanning $\mathrm{SNR} \in [3, 10]$, covering the range from marginally detectable to clearly visible transients. The SNR was measured using circular aperture photometry with an aperture of radius $r = 0.6731\, \times \mathrm{FWHM}$ and a background annulus spanning $[1.5r,\, 2.5r]$. The noise was estimated with

\begin{equation}\label{eq:noise}
\sigma = \sqrt{\frac{\max(F,0)}{G} + N_\mathrm{ap}\sigma_\mathrm{bg}^2},
\end{equation}

where $F$ is the background-subtracted aperture flux, $G = 1\,\mathrm{e^-\,ADU^{-1}}$ is the detector gain, $N_\mathrm{ap}$ is the number of pixels within the aperture, and $\sigma_\mathrm{bg}$ is the per-pixel background standard deviation measured from the annulus; because the inputs are decorrelated difference images, $\sigma_\mathrm{bg}$ already includes noise contributions from both the science and reference frames. Convergence was declared when $|\mathrm{SNR}_\mathrm{achieved} - \mathrm{SNR}_\mathrm{target}|/\mathrm{SNR}_\mathrm{target} < 20\%$ within ten iterations. For each successful injection, a $64 \times 64$-pixel cutout centred on the injection position was extracted and saved.

\subsection{Negative Samples}
\label{subsec:negative_samples}

We generated two complementary sets of negative examples to expose the classifier to the diversity of non-transient signals present in difference images.

\textbf{Background negatives:} For each difference image, up to $10{,}000$ positions were sampled at random from low-flux regions, defined as pixels below the 40th percentile of valid pixel values. Each candidate was accepted only if the corresponding $64 \times 64$ patch passed the same validity criteria applied to injection sites, and only if it lay at least 32 pixels from any previously accepted background cutout. These cutouts represent the featureless sky background and diffuse residuals that constitute the dominant false-positive population at low detection thresholds. These cutouts are included as a regularization class to prevent the network from exploiting low-level flux or background structure, even though they do not appear as classifier inputs in the operational pipeline. These cutouts show the same kind of sky as the positives but contain no central source, so the network cannot classify a cutout as real from its background or flux level alone and has to rely on the point source itself.

\textbf{Hard negatives from real peaks:} Real point-like sources detected in the difference images served as a second class of negatives. The background level of each image was estimated by iterative $3\sigma$ clipping, and candidate peaks were identified as local maxima exceeding a $3\sigma$ threshold above this background. Peak positions were refined to sub-pixel accuracy using intensity-weighted centroiding, and duplicates were removed using a brightness-adaptive minimum separation criterion. Candidates within 32 pixels of the image edge were discarded to avoid incomplete cutouts. We did not classify these peaks individually. Each one is labelled bogus
because the difference images contain no injected sources at this stage, so every detection is by construction a non-injected signal. The sample is therefore defined 
operationally, as the set of detections that the same peak finder produces in practice, rather than by morphology. It is expected to be dominated by noise fluctuations
and subtraction residuals of stars and galaxies, which are the false positives the network must learn to reject. Full details of the centroiding procedure and duplicate-rejection rules are given in Appendix~\ref{app:hard_negatives}. The peak-finding procedure closely mirrors the operational detection pipeline, ensuring these hard negatives are representative of the false-positive population the classifier encounters at inference time.

\subsection{Training Procedure}
We refer to each of the six architectures described in Sect.~\ref{sec:models}
as a \textit{model family}, and to an individual trained network within a given family as a \textit{member}. For each family, four members were trained independently, starting from different random weight initialisations and using a distinct \texttt{WeightedRandomSampler} seed to draw training batches (see below), so that members of the same family differ only in these two stochastic factors and never in architecture. The six families, each represented by four such members, together make up the full ensemble of $6 \times 4 = 24$ trained networks used throughout this work.
Each of the 24 ensemble members was trained independently to minimise binary
cross-entropy loss, a standard measure of how well predicted probabilities
match true binary labels, defined as
\begin{equation}\label{eq:bce}
\mathcal{J} = -\frac{1}{N}\sum_{i=1}^{N}\left[y_i \log \hat{p}_i + (1-y_i)\log(1-\hat{p}_i)\right],
\end{equation}
where $y_i \in \{0,1\}$ is the true label and $\hat{p}_i$ is the predicted
transient probability for sample $i$.
Prior to full training, hyperparameter optimization (HPO), which is the process of
selecting model configuration choices such as learning rate and batch size that
are not learned during training, was performed for each model family
independently using the Optuna framework \citep{akiba2019optuna}, running 25
trials each evaluated over 15 epochs on the validation set, with early pruning
via a median pruner. The search space comprised: learning rate
$\eta \in [10^{-5}, 10^{-3}]$ (log-uniform), weight decay
$\lambda \in [10^{-6}, 10^{-2}]$ (log-uniform),
optimiser $\in \{\text{Adam}, \text{AdamW}\}$, batch size $\in \{16, 32, 64\}$, and classifier head dropout $\in [0.1, 0.4]$ for CNN families; for DeiT-Tiny the head dropout was fixed at $0.3$. The best
hyperparameters are listed in Table~\ref{tab:hps}.
\begin{table}[h]
\centering
\caption{Best hyperparameters found by Optuna HPO for each model family.}
\label{tab:hps}
\begin{tabular}{lccccc}
\hline
Model & $\eta$ & $\lambda$ & Optimiser & Batch size & Dropout \\
\hline
DenseNet-169    & $9.45\times10^{-4}$ & $3.42\times10^{-6}$ & AdamW & 32 & 0.21 \\
ResNeXt-50      & $6.27\times10^{-4}$ & $3.27\times10^{-6}$ & AdamW & 32 & 0.30 \\
RegNetY-016     & $4.06\times10^{-4}$ & $9.69\times10^{-3}$ & Adam  & 32 & 0.11 \\
EfficientNet-B0 & $9.25\times10^{-4}$ & $2.73\times10^{-3}$ & Adam  & 16 & 0.28 \\
ConvNeXt-Tiny   & $7.28\times10^{-5}$ & $4.17\times10^{-4}$ & Adam  & 64 & 0.29 \\
DeiT-Tiny       & $9.29\times10^{-5}$ & $1.33\times10^{-5}$ & Adam  & 32 & 0.30 \\
\hline
\end{tabular}
\end{table}
CNN families were trained for a maximum of $E = 15$ epochs and DeiT-Tiny
for a maximum of $E = 30$ epochs, with early stopping patience of 5 and 10
epochs respectively. The learning rate was scheduled with cosine annealing
with warm restarts \citep{loshchilov2016sgdr}, using a base restart period
of $T_0 = \max(10, \lfloor E/4 \rfloor)$ epochs (i.e.\ $T_0 = 10$ for all
models) and a period multiplier $T_\mathrm{mult} = 2$.
To address class imbalance and promote ensemble diversity, each member was
assigned a \texttt{WeightedRandomSampler} seeded uniquely per member.
Gradient norms were clipped to 1.0 to stabilise training.

\section{Results}
\label{sec:Results}
\subsection{Injection-Recovery Evaluation}
To characterise peak-finder completeness, 2231 synthetic transients were injected into five 
held-out Roman difference images at random positions within the valid image footprint, using the same procedure as for the training positives (Sect.~\ref{sub:psf_injection}), and passed through the $3\sigma$ peak finder. Because most of each field is blank sky, the injections land mostly on low-background sky rather than on or near galaxies. Real supernovae, by contrast, occur on or near their host galaxies, where imperfect template subtraction leaves behind residual background structure that is not present at our injection sites. In practice, such residuals do not subtract away cleanly, which raises the local noise and changes peak significance in ways our test does not capture. Because transients were injected at random positions rather than at realistic host-galaxy locations weighted by galaxy surface brightness, the completeness estimates reported here may be optimistic; set-up C below tests injections on host galaxies directly (Sect.~\ref{sec:host_injection}). 

We refer to this evaluation as set-up A. Like the training positives, these sources were added directly to the difference images after subtraction (Sect.~\ref{sub:psf_injection}), so they keep the model PSF and do not pass through the subtraction and decorrelation step that a real transient would. To test the pipeline under more realistic conditions, we repeated the evaluation on the same five fields with two further set-ups, each changing one factor at a time. In set-up B, 500 sources per field were added to the science images at uniformly random positions (at least 50 pixels apart and 32 pixels from the image edge, with no exclusion around existing sources). In set-up C, 500 galaxies per field were drawn from the OpenUniverse2024 truth catalogue with the same criteria, and a source was added to the science image at each galaxy position. In both, the injected science images were differenced against the same templates with \texttt{phrosty}, the achieved SNR was measured afterwards on the difference image with the same aperture photometry, and only injections with achieved $\mathrm{SNR}\in[3,10]$ were kept (1005 in B, 1064 in C). The remaining injections are still present in the images, so peaks within 5 pixels of them (584 in B, 558 in C) were excluded from both classes rather than counted as bogus detections. The comparison A$\to$B isolates the effect of the injection stage, and B$\to$C that of the host environment. The remainder of this subsection reports the results for set-up A; Sect.~\ref{sec:host_injection} compares the three set-ups, and Sect.~\ref{sec:presub_training} tests classifiers retrained on sources injected before subtraction.

\begin{figure}[ht]
    \centering
    \includegraphics[width=\columnwidth]{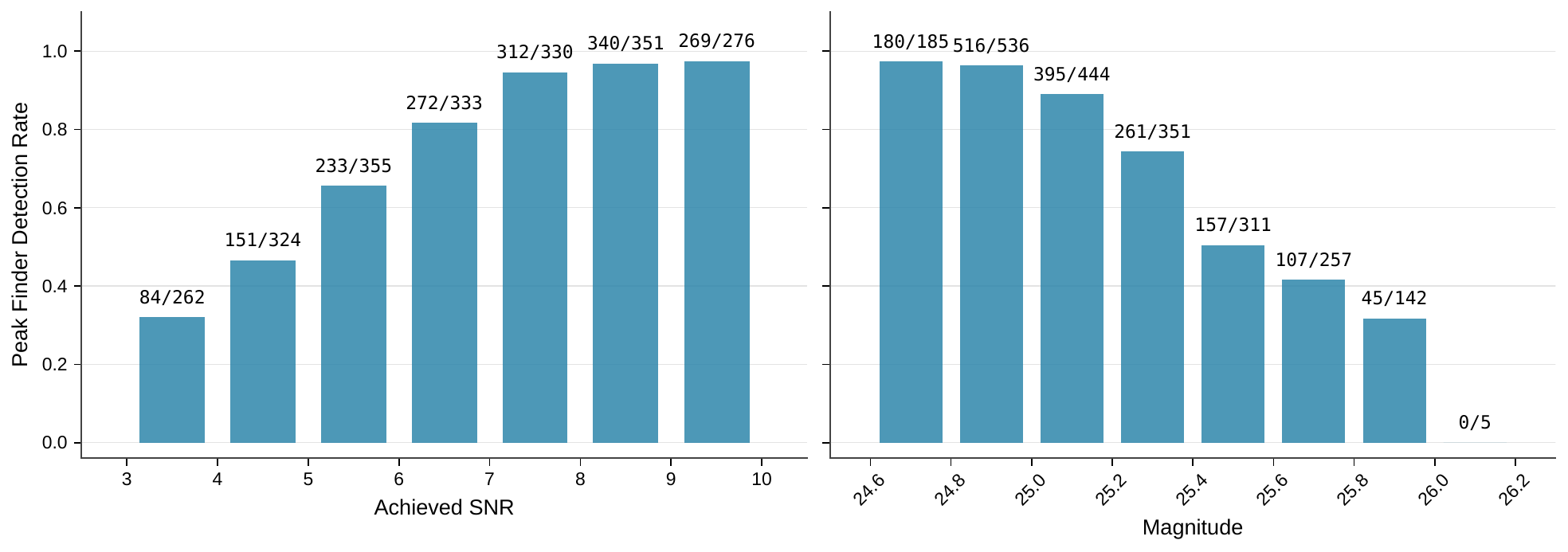}
    \caption{%
        Peak-finder detection rate as a function of achieved SNR (\textit{left}) and corresponding R062 magnitude (\textit{right}) for 2231 synthetic transients injected into five
        held-out Roman difference images (set-up A). Each bar spans a 1.0 SNR bin or a 0.2 mag bin; the fraction annotated above each bar gives the number of injections recovered by the $3\sigma$ peak
        finder relative to the total injected in that bin. Sources not recovered here are never presented to the downstream classifier and therefore set a hard ceiling on end-to-end pipeline
        completeness.
    }
    \label{fig:peak_finder_detection_rate}
\end{figure}

Fig.~\ref{fig:peak_finder_detection_rate} shows the recovery rate as a function of achieved SNR (\textit{left}) and corresponding R062 magnitude (\textit{right}), with each bar spanning a 1.0 SNR bin or a 0.2 mag bin. The figure shows set-up A only: in set-ups B and C the SNR is measured after injection and scatters around the true value, so their faintest bins would suggest a misleadingly high completeness (Sect.~\ref{sec:host_injection}). Recovery rises steeply with SNR, from ${\sim}$$32\%$ at 
$\mathrm{SNR}\sim 3$--$4$ to ${\gtrsim}97\%$ above $\mathrm{SNR}\sim 8$, corresponding to R062 magnitudes of $m\sim 25.8$ and $m\sim 25.0$ respectively. Integrated over all bins, 1661 of 2231 injections were recovered ($74.5\%$), and these peaks were forwarded to the ensemble 
classifier as detection candidates. A small residual population of high-significance injections (SNR~[9,10]) is also missed by the peak finder; visual inspection (Appendix~\ref{app:missed_snr910}, Fig.~\ref{fig:missed_snr910}) shows that six of the seven sources fall in regions of the difference image lying outside the valid image-subtraction footprint. Of the $25{,}000$ peaks passed to the classifier in total, 1661 were spatially matched to an injection site (positives) and $23{,}339$ were unmatched real detections such as residual PSFs and image artifacts, constituting the hard-negative population the classifier must learn to reject, yielding a class imbalance of approximately $14{:}1$. The remaining $25.5\%$ of injections missed by the peak finder are never presented to the classifier, and therefore represent a hard ceiling on end-to-end pipeline sensitivity.

\subsubsection{Ensemble classifier performance}
\label{sec:ensemble_performance}
\begin{figure}[h]
\centering
\includegraphics[width=0.75\linewidth]{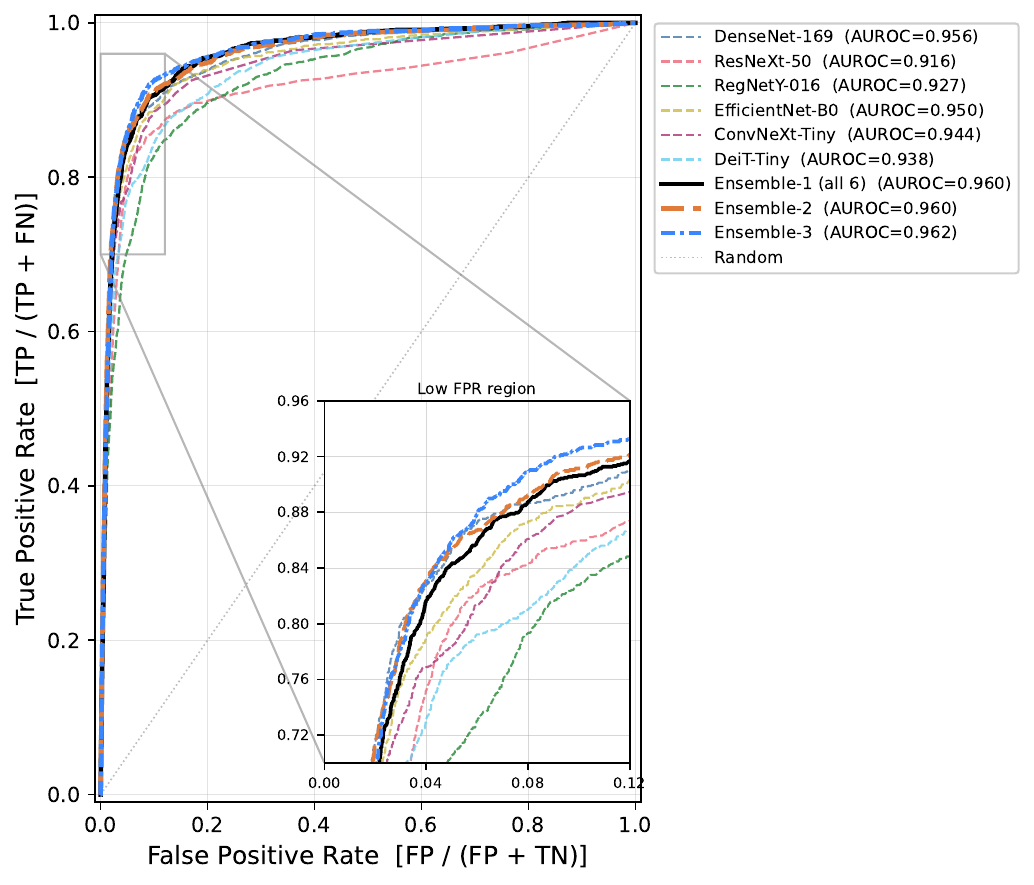}
\caption{Receiver operating characteristic (ROC) curves for the six individual model families and three ensemble combinations, evaluated on the injection-recovery test set spanning five difference images (set-up A).
    A ROC curve measures a classifier's ability to distinguish true positives (real transients) from FP (artifacts or noise peaks) across
    all possible detection thresholds; a perfect classifier occupies the
    top-left corner (AUROC $= 1.0$), while a random guess follows the dotted diagonal (AUROC $= 0.5$). Thin dashed lines show the per-family curves; thick lines show Ensemble-1 (all six families; AUROC $= 0.960$, solid black), Ensemble-2 (the two highest-AUROC families, DenseNet-169 and EfficientNet-B0; AUROC $= 0.960$, dashed orange), and Ensemble-3 (Ensemble-2 plus ResNeXt-50; AUROC $= 0.962$, dash-dot blue). Individual family AUROCs range from $0.916$ (ResNeXt-50) to $0.956$ (DenseNet-169). All three ensembles lie within AUROC $0.960$--$0.962$, a spread comparable to the run-to-run evaluation noise ($\sigma \leq 0.004$; five repeated runs).
    The inset zooms into the low-FPR region, where Ensemble-3 lies above the other curves, consistent with its lower FP/TP at the $90\%$ TP operating point.}
\label{fig:roc_curves}
\end{figure}

We summarize classifier performance using the area under the receiver
operating characteristic curve (AUROC), a threshold-independent metric that measures how well a classifier separates the two classes across all possible decision boundaries; a value of 1.0 indicates perfect discrimination and 0.5 corresponds to chance-level performance.
The six individual model families achieve AUROCs ranging from $0.916$
(ResNeXt-50) to $0.956$ (DenseNet-169), with the transformer-based
DeiT-Tiny achieving $0.938$ (Table~\ref{tab:auroc}; Fig.~\ref{fig:roc_curves}).

We evaluated three ensemble combinations: Ensemble-1, the full ensemble aggregating all six families (AUROC $= 0.960$), and two smaller, nested ensembles. Ensemble-2 combines only the two highest-performing families, DenseNet-169 and EfficientNet-B0 (AUROC $= 0.960$), and Ensemble-3 extends Ensemble-2 with a third convolutional family, ResNeXt-50 (AUROC $= 0.962$), to test whether a further member helps. We keep this choice fixed rather than re-selecting the third member by AUROC (see below). All three ensembles reach a higher AUROC than any individual family and are consistent with one another within their uncertainties. Ensemble-1 again has the lowest AUROC of the three ensembles in set-up B and matches them in set-up C (Sect.~\ref{sec:host_injection}).

To assess the significance of AUROC differences between ensemble configurations,
we repeated the injection-recovery evaluation five times with independent random
injection positions, holding the trained model weights fixed. AUROC provides a
useful threshold-independent summary of overall discriminative ability, but since
the scientific objective is to recover as many true positives as possible with
the fewest FP, it does not directly reflect operational performance
at any particular threshold.

The run-to-run standard deviation in AUROC was $\sigma \leq 0.004$ across all
configurations, and the mean AUROCs of the three ensembles fall within
$0.955$--$0.958$, a range comparable to this run-to-run variation; the values of
the primary run (Table~\ref{tab:auroc}) lie at the upper end of the five-run range.
To test whether the small differences between configurations are
statistically meaningful, we applied a paired $t$-test across the five runs,
where the $t$-statistic measures how many standard errors the mean difference
is from zero and the $p$-value gives the probability of observing a difference
this large by chance alone. Because all configurations score the same peaks in
each run, the differences are much more stable than the AUROCs themselves.
Ensemble-3 exceeds Ensemble-2 in every run ($\Delta\mathrm{AUROC} = 0.003$;
$t = 20.3$, $p < 10^{-4}$), and Ensemble-1 lies in between
(Ensemble-1 $-$ Ensemble-2: $\Delta\mathrm{AUROC} = 0.002$, $t = 5.1$, $p = 0.007$;
Ensemble-3 $-$ Ensemble-1: $\Delta\mathrm{AUROC} = 0.001$, $t = 3.8$, $p = 0.02$).
These differences are statistically significant but no larger than the
run-to-run noise, so they are unlikely to be of practical consequence; the
operating points in Sect.~\ref{sec:tpr_thresholds} are the more relevant
comparison. The ranking of the individual families is stable: DenseNet-169 ranks
first in all five runs, EfficientNet-B0 second and ConvNeXt-Tiny third in four
of five (the two swap places in the remaining run), and ResNeXt-50 and
RegNetY-016 occupy the last two places in every run. Re-selecting the third
member by AUROC would therefore choose ConvNeXt-Tiny rather than ResNeXt-50.
That adding ResNeXt-50, individually one of the two weakest families, still
raises the AUROC of Ensemble-2 in every run suggests that the gain comes from
the diversity of its errors rather than from its individual performance.

As an independent check on these run-to-run results, Table~\ref{tab:auroc} reports a 95\% bootstrap confidence interval alongside
each AUROC point estimate, quantifying the sampling uncertainty on that value.
Several of the AUROC differences in Table~\ref{tab:auroc}, and the corresponding
differences between operating points in Table~\ref{tab:tpr_thresholds}, are only
a few per cent, a magnitude comparable to the Poisson fluctuation expected from
a finite injection sample ($N = 2231$; $\sqrt{N} \approx 47$ events, or
$\sim 2\%$). To confirm that differences attributed to architecture reflect
genuine performance gaps rather than sampling noise, we computed nonparametric
bootstrap 95\% confidence intervals for every entry in both
Table~\ref{tab:auroc} and Table~\ref{tab:tpr_thresholds}, using $B = 2000$
resamples, with replacement, of the $25{,}000$ classified peaks ($1661$
positives, $23{,}339$ negatives) underlying the injection-recovery evaluation;
for Table~\ref{tab:tpr_thresholds}, thresholds were held fixed at the values
calibrated on the full sample, so the reported uncertainty captures sampling
variability in precision, recall, FPR, and FP/TP at that fixed operating point
rather than variability in the threshold choice itself. The resulting AUROC
uncertainties in Table~\ref{tab:auroc} range from $\pm 0.005$
(DenseNet-169 and the three ensembles) to $\pm 0.009$ (ResNeXt-50): the
three ensemble configurations remain mutually consistent within their
confidence intervals, whereas the AUROCs of ResNeXt-50 and RegNetY-016 lie
below the intervals of the best families, confirming that these differences
are real rather than an artifact of sampling. At the threshold level, the
precision and FP/TP confidence intervals of the three ensembles and of the
best individual model (DenseNet-169) remain non-overlapping at the $90\%$
operating point, supporting a genuine ensemble advantage there, whereas at
$75\%$ and $50\%$ DenseNet-169 alone performs as well as the ensembles, and
differences among the three ensemble configurations themselves are frequently
comparable to, or smaller than, their bootstrap uncertainty, consistent with
the run-to-run analysis presented above.

Since AUROC alone does not separate the ensemble configurations in any
practically meaningful way, we defer the choice of preferred configuration to
the threshold-level FP/TP analysis in Sect.~\ref{sec:tpr_thresholds}, where
operational performance at fixed true-positive recovery rates distinguishes the
ensembles more concretely, and to the comparison across injection set-ups in
Sect.~\ref{sec:host_injection}. We note that retraining from different random
initialisations could introduce additional variance not captured here.

\begin{table}[h]
\centering
\caption{Per-family and ensemble AUROC from the injection-recovery evaluation. Ensemble-1: all six families; Ensemble-2: EfficientNet-B0 + DenseNet-169; Ensemble-3: EfficientNet-B0 + DenseNet-169 + ResNeXt-50. Uncertainties are 95\% bootstrap confidence-interval half-widths from $B=2000$ resamples (with replacement) of the 25{,}000 classified peaks underlying this table.}
\label{tab:auroc}
\begin{tabular}{lc}
\hline\hline
Model & AUROC \\
\hline
EfficientNet-B0 & $0.950 \pm 0.006$ \\
DenseNet-169 & $0.956 \pm 0.005$ \\
ResNeXt-50 & $0.916 \pm 0.009$ \\
RegNetY-016 & $0.927 \pm 0.007$ \\
DeiT-Tiny & $0.938 \pm 0.006$ \\
ConvNeXt-Tiny & $0.944 \pm 0.006$ \\
\hline
Ensemble-1 & $0.960 \pm 0.005$ \\
Ensemble-2 & $0.960 \pm 0.005$ \\
Ensemble-3 & $0.962 \pm 0.005$ \\
\hline
\end{tabular}
\end{table}

\subsubsection{Threshold operating points}
\label{sec:tpr_thresholds}
Table~\ref{tab:tpr_thresholds} reports the per-family and ensemble classifier
thresholds required to achieve $90\%$, $75\%$, and $50\%$ true-positive
recovery rates, where the false-positive count is the number of difference-image
peaks flagged as transients that do not correspond to any injected source.
Individual family rankings shift across operating points, and no single
configuration achieves the fewest false positives in every regime.

At the $90\%$ TP operating point, all families require aggressive thresholds ($\leq 0.011$), resulting in substantial false-positive rates. Among individual families, DenseNet-169 performs best with an FPR of $10.7\%$ and $\mathrm{FP/TP} = 1.67$ (2501 FP), followed by EfficientNet-B0 ($11.7\%$, 2728 FP), while ResNeXt-50 and RegNetY-016 perform worst, each accepting ${\sim}21\%$ of the bogus peaks ($\mathrm{FP/TP} = 3.25$ and $3.26$). All three ensembles outperform every individual family. Ensemble-3 achieves the best result, with a precision of $0.466$ and $\mathrm{FP/TP} = 1.15$ (1715 FP), a ${\sim}31\%$ reduction in FP relative to the best individual family, while Ensemble-2 and Ensemble-1 reach $\mathrm{FP/TP} = 1.35$ and $1.38$ (2016 and 2064 FP).

At the $75\%$ TP operating point, the picture improves considerably: the FPRs
of the individual families fall to $2.4$--$6.7\%$, with RegNetY-016 the clear
outlier. DenseNet-169 now achieves the highest precision of all configurations
($0.692$, $\mathrm{FP/TP} = 0.45$, FPR $= 2.4\%$, 555 FP), closely followed by
Ensemble-3 ($0.684$, 576 FP) and Ensemble-2 ($0.678$, 591 FP); these three agree
within their bootstrap uncertainties (${\pm}46$--$48$ FP). Ensemble-1 is less
pure ($0.655$, 656 FP).

At the conservative $50\%$ TP operating point, the FPRs of all families fall to
$1.9\%$ or below and the configurations converge. Ensemble-2 achieves the best
result, with a precision of $0.782$ and $\mathrm{FP/TP} = 0.28$ (231 FP),
followed by DenseNet-169 (251 FP) and Ensemble-1 (254 FP).

Taken together, combining families gives the largest gain in the
high-completeness regime, where Ensemble-3 reduces the false positives by about
a third relative to the best single family. At $75\%$ and $50\%$ completeness,
DenseNet-169 and the two smaller ensembles perform equally well within the
uncertainties. Ensemble-2 is the best configuration at $50\%$, tied for best at
$75\%$ and second at $90\%$, whereas Ensemble-1 is never the best, because
averaging in the weaker families dilutes the scores of the strongest ones.
ResNeXt-50 and RegNetY-016 consistently show the highest false-positive rates.

\begin{table*}[ht]
\centering
\scriptsize
\caption{Per-family and ensemble classification thresholds and corresponding
         metrics at three TP recovery operating points, evaluated on the
         injection-recovery test set (set-up A). At each operating point the threshold
         is chosen to achieve the target true-positive recovery rate; all
         other metrics follow from that choice. FPR = false-positive rate;
         FP/TP = number of false positives per true positive. Ensemble-1:
         all six families; Ensemble-2: EfficientNet-B0 + DenseNet-169;
         Ensemble-3: EfficientNet-B0 + DenseNet-169 + ResNeXt-50. Bold
         entries indicate the best FP and FP/TP at each operating point.
         Uncertainties on Precision, Recall, FPR, TP, FP, and FP/TP are 95\%
         bootstrap confidence-interval half-widths ($B=2000$ resamples, with
         replacement, of the classified peak population, at the fixed
         threshold given in column 2).}
\label{tab:tpr_thresholds}
\begin{tabular}{lccccccc}
  \hline\hline
  Model & Threshold & Precision & Recall & FPR & TP & FP & FP/TP \\
  \hline
  \multicolumn{8}{c}{$90\%$ TP recovery} \\
  \hline
  EfficientNet-B0  & 0.01096 & $0.354 \pm 0.014$ & $0.900 \pm 0.015$ & $0.117 \pm 0.004$ & $1495 \pm 74$ & $2728 \pm 94$ & $1.82 \pm 0.11$ \\
  DenseNet-169     & 0.00288 & $0.374 \pm 0.015$ & $0.901 \pm 0.014$ & $0.107 \pm 0.004$ & $1496 \pm 73$ & $2501 \pm 94$ & $1.67 \pm 0.11$ \\
  ResNeXt-50       & 0.00016 & $0.235 \pm 0.010$ & $0.901 \pm 0.014$ & $0.208 \pm 0.005$ & $1496 \pm 75$ & $4864 \pm 126$ & $3.25 \pm 0.18$ \\
  RegNetY-016      & 0.00466 & $0.235 \pm 0.010$ & $0.900 \pm 0.014$ & $0.209 \pm 0.005$ & $1495 \pm 73$ & $4873 \pm 121$ & $3.26 \pm 0.18$ \\
  DeiT-Tiny        & 0.00138 & $0.263 \pm 0.011$ & $0.900 \pm 0.014$ & $0.180 \pm 0.005$ & $1495 \pm 73$ & $4197 \pm 116$ & $2.81 \pm 0.16$ \\
  ConvNeXt-Tiny    & 0.00028 & $0.315 \pm 0.012$ & $0.909 \pm 0.013$ & $0.140 \pm 0.004$ & $1510 \pm 74$ & $3277 \pm 104$ & $2.17 \pm 0.13$ \\
  \hline
  Ensemble-1       & 0.05046 & $0.420 \pm 0.015$ & $0.900 \pm 0.014$ & $0.088 \pm 0.004$ & $1495 \pm 72$ & $2064 \pm 83$ & $1.38 \pm 0.09$ \\
  Ensemble-2       & 0.02167 & $0.426 \pm 0.016$ & $0.900 \pm 0.014$ & $0.086 \pm 0.004$ & $1495 \pm 74$ & $2016 \pm 86$ & $1.35 \pm 0.09$ \\
  Ensemble-3       & 0.03822 & $0.466 \pm 0.017$ & $0.900 \pm 0.014$ & $0.073 \pm 0.003$ & $1495 \pm 74$ & $\mathbf{1715 \pm 79}$ & $\mathbf{1.15 \pm 0.08}$ \\
  \hline
  \multicolumn{8}{c}{$75\%$ TP recovery} \\
  \hline
  EfficientNet-B0  & 0.30990 & $0.648 \pm 0.021$ & $0.750 \pm 0.020$ & $0.029 \pm 0.002$ & $1246 \pm 67$ & $678 \pm 50$ & $0.54 \pm 0.05$ \\
  DenseNet-169     & 0.38287 & $0.692 \pm 0.022$ & $0.750 \pm 0.021$ & $0.024 \pm 0.002$ & $1246 \pm 67$ & $\mathbf{555 \pm 46}$ & $\mathbf{0.45 \pm 0.05}$ \\
  ResNeXt-50       & 0.04776 & $0.573 \pm 0.020$ & $0.750 \pm 0.021$ & $0.040 \pm 0.002$ & $1246 \pm 66$ & $928 \pm 58$ & $0.74 \pm 0.06$ \\
  RegNetY-016      & 0.01928 & $0.442 \pm 0.018$ & $0.750 \pm 0.020$ & $0.067 \pm 0.003$ & $1246 \pm 68$ & $1574 \pm 75$ & $1.26 \pm 0.09$ \\
  DeiT-Tiny        & 0.25469 & $0.552 \pm 0.020$ & $0.750 \pm 0.021$ & $0.043 \pm 0.003$ & $1246 \pm 66$ & $1010 \pm 61$ & $0.81 \pm 0.07$ \\
  ConvNeXt-Tiny    & 0.32522 & $0.608 \pm 0.021$ & $0.750 \pm 0.021$ & $0.034 \pm 0.002$ & $1246 \pm 67$ & $805 \pm 55$ & $0.65 \pm 0.06$ \\
  \hline
  Ensemble-1       & 0.30836 & $0.655 \pm 0.022$ & $0.750 \pm 0.020$ & $0.028 \pm 0.002$ & $1246 \pm 68$ & $656 \pm 50$ & $0.53 \pm 0.05$ \\
  Ensemble-2       & 0.35924 & $0.678 \pm 0.022$ & $0.750 \pm 0.021$ & $0.025 \pm 0.002$ & $1246 \pm 68$ & $591 \pm 48$ & $0.47 \pm 0.05$ \\
  Ensemble-3       & 0.31306 & $0.684 \pm 0.021$ & $0.750 \pm 0.021$ & $0.025 \pm 0.002$ & $1246 \pm 68$ & $576 \pm 48$ & $0.46 \pm 0.04$ \\
  \hline
  \multicolumn{8}{c}{$50\%$ TP recovery} \\
  \hline
  EfficientNet-B0  & 0.85170 & $0.761 \pm 0.024$ & $0.500 \pm 0.024$ & $0.011 \pm 0.001$ & $831 \pm 56$ & $261 \pm 32$ & $0.31 \pm 0.04$ \\
  DenseNet-169     & 0.74892 & $0.768 \pm 0.025$ & $0.500 \pm 0.024$ & $0.011 \pm 0.001$ & $831 \pm 56$ & $251 \pm 30$ & $0.30 \pm 0.04$ \\
  ResNeXt-50       & 0.46049 & $0.686 \pm 0.026$ & $0.500 \pm 0.024$ & $0.016 \pm 0.002$ & $831 \pm 54$ & $381 \pm 38$ & $0.46 \pm 0.06$ \\
  RegNetY-016      & 0.52253 & $0.652 \pm 0.026$ & $0.500 \pm 0.025$ & $0.019 \pm 0.002$ & $831 \pm 57$ & $443 \pm 40$ & $0.53 \pm 0.06$ \\
  DeiT-Tiny        & 0.74974 & $0.726 \pm 0.027$ & $0.500 \pm 0.025$ & $0.013 \pm 0.002$ & $831 \pm 55$ & $314 \pm 36$ & $0.38 \pm 0.05$ \\
  ConvNeXt-Tiny    & 0.99907 & $0.751 \pm 0.026$ & $0.500 \pm 0.025$ & $0.012 \pm 0.001$ & $831 \pm 56$ & $275 \pm 32$ & $0.33 \pm 0.05$ \\
  \hline
  Ensemble-1       & 0.70059 & $0.766 \pm 0.025$ & $0.500 \pm 0.025$ & $0.011 \pm 0.001$ & $831 \pm 55$ & $254 \pm 31$ & $0.31 \pm 0.04$ \\
  Ensemble-2       & 0.79910 & $0.782 \pm 0.024$ & $0.500 \pm 0.025$ & $0.010 \pm 0.001$ & $831 \pm 54$ & $\mathbf{231 \pm 30}$ & $\mathbf{0.28 \pm 0.04}$ \\
  Ensemble-3       & 0.66678 & $0.761 \pm 0.025$ & $0.500 \pm 0.024$ & $0.011 \pm 0.001$ & $831 \pm 56$ & $261 \pm 32$ & $0.31 \pm 0.04$ \\
  \hline
  \end{tabular}
  \end{table*}
\subsubsection{Detection Rate as a Function of SNR and Magnitude for Ensemble-2}

\begin{figure*}[ht]
    \centering
    \includegraphics[width=\textwidth]{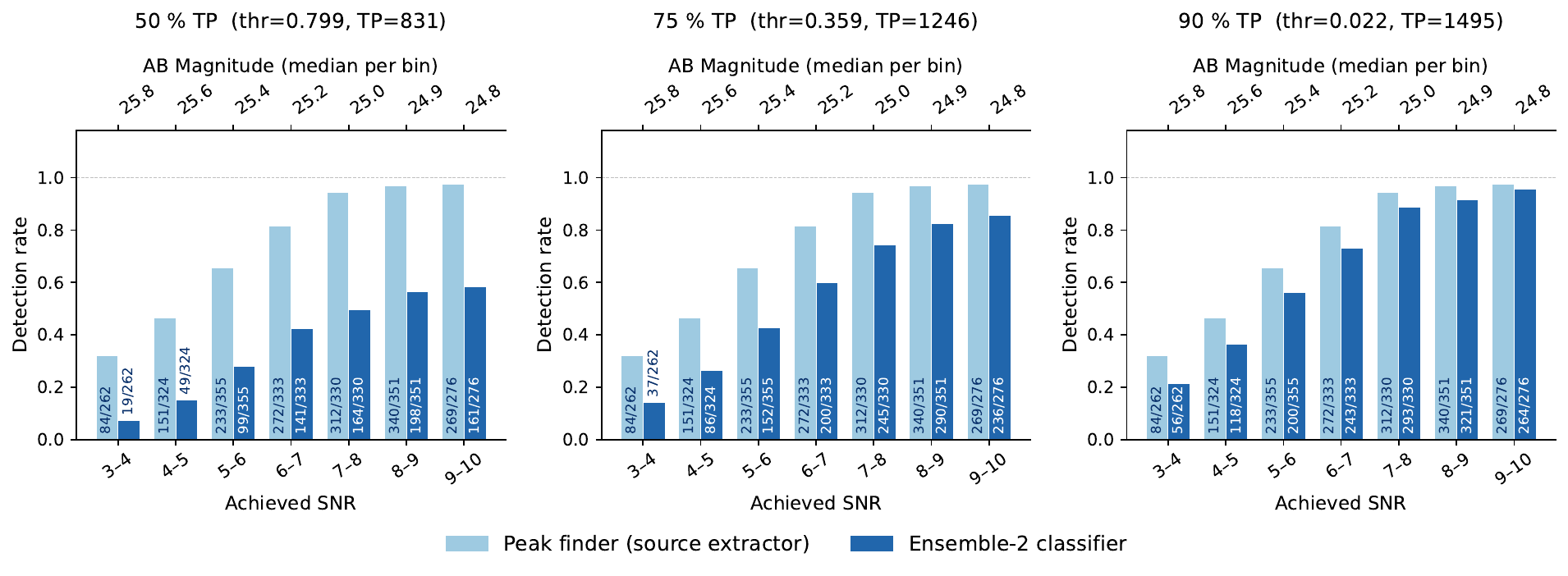}
    \caption{
         Detection rate vs.\ achieved SNR (\textit{bottom axis}) and median R062 AB
magnitude per bin (\textit{top axis}) for the peak finder (light blue) and the
Ensemble-2 classifier (dark blue). The three panels show the classifier at
three operating points: 50\% (\textit{left}; thr $= 0.799$), 75\%
(\textit{middle}; thr $= 0.359$), and 90\% (\textit{right}; thr $= 0.022$)
true positive recovery. The peak-finder bars are identical in all panels. 
    }
    \label{fig:detection_rate}
\end{figure*}

Fig.~\ref{fig:detection_rate} shows the end-to-end detection rate for
Ensemble-2, the configuration we recommend for deployment
(Sect.~\ref{sec:host_injection}), as a function of SNR and magnitude.
Ensemble-1 gives detection rates within 4 percentage points of these in every
SNR bin at the same TP operating points. Pipeline completeness is limited by two
factors: the peak finder misses faint, low-SNR sources entirely, and the
classifier rejects additional candidates depending on the chosen threshold.
The peak finder sets a hard ceiling that no threshold choice can overcome,
recovering only ${\sim}32\%$ of injections at $\mathrm{SNR}\sim3$--$4$ and
rising steeply to ${\gtrsim}97\%$ above $\mathrm{SNR}\sim8$, regardless of
any downstream classification decision.

At the aggressive $90\%$ operating point ($\mathrm{thr} = 0.022$), Ensemble-2
closely tracks this ceiling at high SNR, reaching $0.89$, $0.91$, and
$0.96$ at $\mathrm{SNR}\sim7$--$8$, $8$--$9$, and $9$--$10$ respectively,
indicating that the classifier rejects very few additional candidates at this
threshold. As the threshold is raised to the $50\%$ operating point
($\mathrm{thr} = 0.799$), recovery rates drop substantially in every bin,
with the largest losses at low SNR where only ${\sim}7\%$ of
$\mathrm{SNR}\sim3$--$4$ injections are recovered.

The top axis of each panel expresses the same results in AB magnitude, with median values spanning $m_\mathrm{AB} \sim 24.8$ (SNR 9--10) to $\sim 25.8$ (SNR 3--4). At the bright end ($m_\mathrm{AB} \sim 24.8$--$24.9$), detection is robust. The peak finder recovers ${\sim}97\%$ of injections, and Ensemble-2 achieves $96\%$, $86\%$, and $58\%$ at the 90\%, 75\%, and 50\% TP thresholds, respectively.

Recovery falls steadily toward fainter sources. At $m_\mathrm{AB} \sim 25.0$ (SNR 7--8), Ensemble-2 still reaches $89\%$, $74\%$, and $50\%$ across the three thresholds. Beyond this,
performance drops sharply: at the faintest bin ($m_\mathrm{AB} \sim 25.8$, SNR 3--4), the peak finder recovers only $32\%$ of injections, and Ensemble-2 falls to $21\%$, $14\%$, and $7\%$ at the 90\%, 75\%, and 50\% TP thresholds, respectively.

The magnitude range probed ($m_\mathrm{AB} \approx 24.7$--$26.0$ for individual
injections; $\sim 24.8$--$25.8$ for the per-bin medians shown) is set by the
injected SNR range of [3, 10], which matches the training distribution: at fixed
background noise, a factor of $10/3$ in SNR corresponds to
$2.5\log_{10}(10/3) \approx 1.3$~mag. This range was chosen deliberately to
sample the regime in which detection completeness transitions from ${\sim}30\%$
to ${\gtrsim}95\%$. Brighter transients ($\mathrm{SNR} > 10$) lie outside both
the training and test distributions; although they are expected to be recovered
by the peak finder, classifier performance on them has not been tested here.
Within the probed range, recovery degrades steeply toward fainter sources. The
magnitudes shown are median values per SNR bin and represent typical, rather
than exact, brightness levels within each interval.

\subsubsection{Pipeline bottleneck}
The dominant source of missed transients is the peak finder rather than the classifier. Of the 2231 injected sources across five difference images in set-up A, $25.5\%$ (570 sources) were never presented to the classifier because the
$3\sigma$ peak finder failed to recover them. The large majority are faint sources whose flux falls below the detection threshold; a small
number of bright misses are instead caused by injections landing outside the valid image-subtraction footprint or by peak deduplication
(Appendix~\ref{app:missed_snr910}). The ensemble AUROCs of $0.960$ (Ensemble-1), $0.960$ (Ensemble-2), and $0.962$ (Ensemble-3) apply only to the 1661 peaks that were matched to injection sites and reached the classifier; end-to-end sensitivity is therefore primarily limited by the detection threshold rather than classification accuracy.

Concretely, at the $90\%$ TP classifier operating point Ensemble-2 recovers
$1495$ of $2231$ injected sources end-to-end, corresponding to a pipeline
completeness of $67.0\%$. At the more conservative $75\%$ TP operating
point, \mbox{Ensemble-2} recovers $1246$ sources end-to-end ($55.8\%$ pipeline
completeness), with a false-positive-to-true-positive ratio of $0.5$. The end-to-end completeness is the product of the peak-finder recovery fraction and the classifier recall, so the $25.5\%$ of injections lost at the peak-finding stage caps pipeline completeness at $74.5\%$ regardless of the classifier threshold. 
Future improvements should therefore focus on lowering or adapting the
peak-finding threshold, for example through matched filtering or a learned
detection stage, before further optimising classifier purity, as gains in
classifier performance are bounded above by the fraction of sources the peak finder presents to it.

\subsection{Comparison of Injection Set-ups}
\label{sec:host_injection}
In set-up A, the injected sources were added directly to the difference
images, in the same way as the training positives. A real transient, however,
appears in the science image and passes through image subtraction before it
reaches the pipeline. Set-ups B and C (Sect.~\ref{sec:Results}) reproduce
this: in both, sources were added to the science images before subtraction,
at random positions in B and on host galaxies in C. Comparing A with B
therefore shows the effect of the injection stage alone, and comparing B with
C the effect of the host galaxy alone. Table~\ref{tab:injection_ladder}
summarizes the results, and Fig.~\ref{fig:injection_ladder_snr} shows the
recovery as a function of SNR. Unless stated otherwise, we quote values for
Ensemble-2, the configuration we recommend for deployment: it has fewer
false positives than Ensemble-1 in all three set-ups
(Sect.~\ref{sec:setup_ensembles}), and it is three times cheaper to run.
Table~\ref{tab:injection_ladder} lists the values for all models.

\subsubsection{Comparison metrics}
The three set-ups contain different numbers of injected sources, while the
number of bogus peaks is about the same. Among the classified peaks there are
therefore about 14 bogus peaks per injected source in A, but 28 in B and 25 in
C. Precision and FP/TP, used in Sect.~\ref{sec:tpr_thresholds}, depend
directly on this ratio: with twice as many bogus peaks per real source, a
classifier of identical quality produces roughly twice as many false
positives per true positive. These quantities would therefore make B and C
look worse even if the classifier performed equally well on all three sets.
We instead compare the set-ups with three quantities that do not depend on
this ratio.

The first is the AUROC, introduced in Sect.~\ref{sec:ensemble_performance}, which
summarizes how well the classifier separates the two classes over all
possible thresholds. The other two describe the classifier at a single
threshold. The false-positive rate (FPR) is the fraction of bogus peaks that
the classifier wrongly accepts as transients, and the true-positive rate (TPR)
is the fraction of injected sources that it correctly accepts. For the
\emph{TPR at fixed FPR}, we set the threshold so that only $1\%$ of the bogus
peaks are accepted and ask what fraction of the injected sources still passes.
This measures how many transients the pipeline keeps when the alert stream
must be kept clean, the high-purity regime most relevant for follow-up. For
the \emph{FPR at fixed TPR}, we set the threshold so that $75\%$ of the
injected sources are accepted and ask what fraction of the bogus peaks passes
with them. This measures the cost, in contamination, of reaching a given
completeness. The two quantities look at the same trade-off from opposite
ends: the first fixes the contamination and measures the completeness, the
second fixes the completeness and measures the contamination. Because each is
a fraction of one class only, neither depends on how many sources of each
class are present.

As in Sect.~\ref{sec:ensemble_performance}, uncertainties are 95\% bootstrap intervals
($B=2000$), obtained by resampling the injected sources and the bogus peaks
separately. They account for the finite number of injected sources, but not
for the particular choice of injection positions, since B and C are each a
single realisation.

\subsubsection{Effect of the injection stage}
\label{sec:injection_stage}
Moving the injection before subtraction does not degrade the classifier. The
AUROC of Ensemble-2 is $0.960$ in A and $0.966$ in B (95\% interval on the
difference $-0.013$ to $+0.003$), and the other two ensembles also agree
between the two set-ups within the uncertainties ($0.960$ and $0.962$ for
Ensemble-1, $0.962$ and $0.965$ for Ensemble-3).

In the high-purity regime, B is in fact the easier set. With the threshold
set so that $1\%$ of the bogus peaks pass, Ensemble-2 keeps $50\%$ of the
injected sources in A and $65\%$ in B (95\% interval on the difference
$9$--$22$ percentage points). Seen from the other end, reaching $75\%$
completeness requires accepting $2.5\%$ of the bogus peaks in A and $1.9\%$
in B, a difference that is not significant ($-0.2$ to $+1.2$ percentage
points). For Ensemble-1 the fraction kept at
$\mathrm{FPR}=1\%$ rises from $47\%$ to $63\%$, and its FPR at $75\%$
completeness changes from $2.8\%$ to $2.5\%$. Part of the difference arises because
the sources in B are on average brighter than those in A
(Sect.~\ref{sec:ladder_snr}), but it
persists when the sources in B are reweighted to the SNR distribution of A:
Ensemble-2 then keeps $63\%$ at $\mathrm{FPR}=1\%$ and accepts $2.4\%$ of
the bogus peaks at $75\%$ completeness. During subtraction, a source is
convolved with the matching kernel and decorrelated together with the noise,
so its profile in the difference image differs from the model PSF used for
the training positives. Although the classifiers were trained only on
sources added after subtraction, they separate sources that have passed
through subtraction from bogus detections at least as well.

\subsubsection{Effect of the host galaxy}
Moving the sources from random positions onto host galaxies changes little
further. The AUROC of Ensemble-2 decreases from $0.966$ to $0.958$, the
fraction of sources kept at $\mathrm{FPR}=1\%$ changes from $65\%$ to $64\%$,
and the FPR at $75\%$ completeness from $1.9\%$ to $2.1\%$. For all three
ensembles, the 95\%
intervals on all three B$-$C differences include zero, and every individual
family changes by at most ${\sim}0.01$ in AUROC. Once the sources have passed
through subtraction, the presence of a host galaxy adds little difficulty for
the classifier. This also holds within each SNR range: in bins of achieved
SNR $3$--$5$, $5$--$7$ and $7$--$10$, the fraction of Ensemble-2 detections kept
at $\mathrm{FPR}=1\%$ differs between B and C by at most $6$ percentage points,
with every 95\% interval including zero, and the peak finder recovers
$87\%$ of the sources in C compared with $84\%$ in B. Only the brightest
hosts show a hint of an effect. Splitting the sources in C into thirds by
the host-galaxy flux in the truth catalogue, at a similar median SNR of
${\sim}7.5$ in each third, the fraction kept at $\mathrm{FPR}=1\%$ falls from
$69\%$ for the faintest hosts to $61\%$ for the brightest (difference $-8$
points, 95\% interval $-15$ to $0$), and for the brightest $10\%$ of hosts it
is $57\%$, compared with $65\%$ in B (interval $-20$ to $+2$ points).

\subsubsection{Model families and ensembles}
\label{sec:setup_ensembles}
Most individual families are affected little. ResNeXt-50 loses the most,
with its AUROC falling from $0.916$ in A to $0.876$ in B and $0.877$ in C and
its FPR at $75\%$ completeness rising from $4.0\%$ to $5.2$--$5.7\%$, whereas
the AUROCs of the other five families change by at most ${\sim}0.01$ (for
example $0.956 \to 0.964 \to 0.959$ for DenseNet-169 and
$0.944 \to 0.952 \to 0.941$ for ConvNeXt-Tiny). DenseNet-169 is the best
individual family in all three set-ups.

Combining all six families is, however, not the best choice, because
Ensemble-1 includes the weaker families. To reach $75\%$ completeness,
Ensemble-1 has to accept $2.8\%$ of the bogus peaks in A and $2.5$--$2.6\%$
in B and C, compared with $2.5\%$ and $1.9$--$2.1\%$ for Ensemble-2 and
$2.5\%$ and $2.0$--$2.1\%$ for Ensemble-3. Both differences are significant
($p<0.05$ in A, B and C) in a paired bootstrap, in which the two ensembles are
compared on the same resampled peaks.

In practice, a survey must fix its thresholds in advance, using simulated
sources, so it matters whether a threshold chosen in one test still gives
about the intended completeness under different conditions. We tested this by
applying the thresholds calibrated in A unchanged to B and C. For Ensemble-2,
the thresholds chosen for $90\%$, $75\%$ and $50\%$ completeness in A still
recover $88$--$90\%$, $71$--$73\%$ and $43$--$44\%$ of the sources in B and
C, close to the intended values. For Ensemble-1 they recover $89\%$,
$69$--$72\%$ and $44$--$45\%$, and for Ensemble-3 $87$--$89\%$, $70\%$ and
$41$--$43\%$; the paired differences between the ensembles are at most
${\sim}2$ percentage points, with 95\% intervals that include zero. At these
transferred thresholds, the fraction of bogus peaks accepted is lower in B and
C than in A (for Ensemble-2, $1.6\%$ instead of $2.5\%$ at the $75\%$
threshold), so thresholds calibrated on injections into the difference images
give close to the intended completeness without increasing the contamination.
Ensemble-2 is therefore the most robust of the three ensembles: it has the
lowest or equal-lowest contamination at $75\%$ completeness and keeps the
most sources at $\mathrm{FPR}=1\%$ in every set-up, and with eight networks
instead of 24 it is also three times cheaper to run.

\subsubsection{Recovery as a function of SNR}
\label{sec:ladder_snr}
\begin{figure}[ht]
    \centering
    \includegraphics[width=\columnwidth]{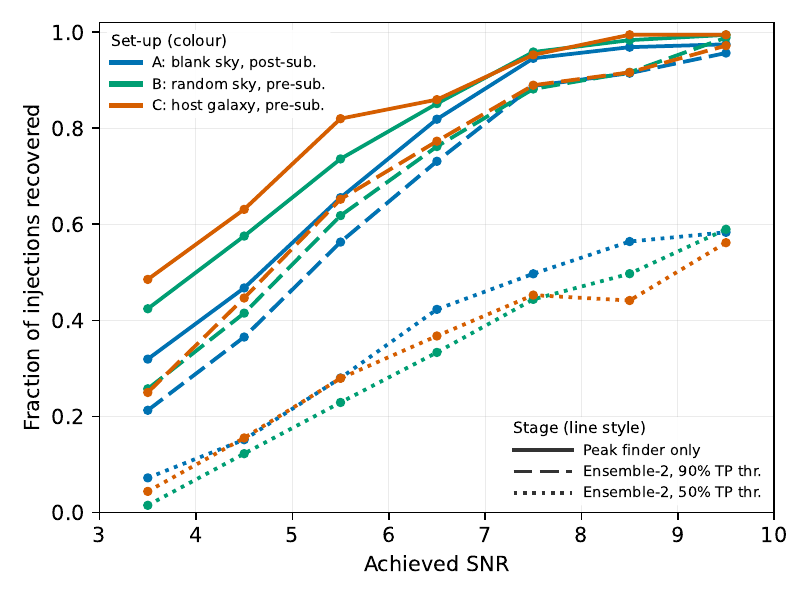}
    \caption{Fraction of injections recovered as a function of achieved SNR
        for set-ups A (blank sky, after subtraction; blue), B (random
        positions, before subtraction; green) and C (host galaxies, before
        subtraction; orange). Solid lines: peak finder only. Dashed and
        dotted lines: end-to-end recovery after Ensemble-2 classification at
        the thresholds calibrated in A for $90\%$ ($0.022$) and $50\%$
        ($0.799$) TP recovery. Bins are 1.0 SNR wide and contain 263--357 (A),
        66--179 (B) and 68--190 (C) injections. Below $\mathrm{SNR}\sim6$ the
        higher peak-finder recovery in B and C is largely due to scatter in
        the measured SNR (see text).}
    \label{fig:injection_ladder_snr}
\end{figure}

Fig.~\ref{fig:injection_ladder_snr} shows the fraction of injections
recovered in each SNR bin, by the peak finder alone (solid lines) and after
classification by Ensemble-2 (dashed and dotted lines).

Above $\mathrm{SNR}\sim6$, the peak finder recovers the same fraction of
sources in all three set-ups, to within $0.04$. Below $\mathrm{SNR}\sim6$, the
recovery in B and C appears higher than in A ($0.42$ and $0.49$ versus $0.32$
at $\mathrm{SNR}=3$--$4$). This difference is not real. In A, each source was
scaled until its measured SNR matched the target value. In B and C, the SNR
was measured after subtraction and is therefore noisy (correlation coefficient
$0.6$ between the requested and measured SNR). As a result, the lowest SNR
bins of B and C also contain brighter sources, which are easier to detect. For
the same reason, the sources in B and C are on average slightly brighter than
in A (median SNR $7.1$ versus $6.5$), which explains part of their higher TPR
at $\mathrm{FPR}=1\%$ (Sect.~\ref{sec:injection_stage}).

After classification at the $90\%$ TP threshold, the three set-ups agree
above $\mathrm{SNR}\sim6$. At the $50\%$ TP threshold, B and C are recovered
less often than A between $\mathrm{SNR}=6$ and $9$, by up to $0.12$. The
classifier therefore gives slightly lower scores to sources that have passed
through subtraction. The bogus peaks in B and C also receive lower scores, so
the purity is not reduced (Table~\ref{tab:injection_ladder}).

\subsubsection{Summary}
Although the classifiers were trained only on sources added to the
difference images after subtraction, they perform at least as well on
sources that have passed through image subtraction, whether at random
positions or on host galaxies (Ensemble-2 AUROC $0.960$, $0.966$ and $0.958$
in A, B and C), and the host galaxy adds no measurable difficulty, apart
from a marginal loss for the brightest hosts.
Thresholds calibrated on injections into the difference images transfer to
B and C with close to the intended completeness and without increasing the
contamination. Most individual families are equally robust, but ResNeXt-50
degrades markedly once the sources pass through subtraction, and among the
configurations tested here, Ensemble-2 is the most robust choice for
deployment.

\begin{table*}[ht]
\centering
\small
\caption{Classifier performance for the three injection set-ups over the
         five held-out fields, with achieved $\mathrm{SNR}\in[3,10]$.
         A: blank sky, added to the difference images after subtraction
         (1661 positives, 23{,}339 negatives). B: random positions, added to
         the science images before subtraction (848 positives, 23{,}568
         negatives). C: host galaxies, added to the science images before
         subtraction (925 positives, 23{,}517 negatives). In B and C, peaks
         on injected sources outside the SNR range are excluded from both
         classes. A$\to$B isolates
         the injection stage and B$\to$C the host environment. TPR at
         FPR $=1\%$: fraction of the injected sources reaching the classifier
         that are accepted when the threshold is set so that only $1\%$ of
         the bogus peaks are accepted (higher is better). FPR at $75\%$ TP:
         fraction of the bogus peaks accepted when the threshold is set on
         each set so that $75\%$ of the injected sources are accepted (lower
         is better). The 95\% bootstrap
         confidence-interval half-widths on the AUROC ($B=2000$) are
         $0.005$--$0.017$; for the ensembles they are $0.03$--$0.06$ on the
         TPR at FPR $=1\%$ and $0.003$--$0.007$ on the FPR at $75\%$ TP.}
\label{tab:injection_ladder}
\begin{tabular}{lccccccccc}
  \hline\hline
  & \multicolumn{3}{c}{AUROC} & \multicolumn{3}{c}{TPR at FPR $=1\%$} & \multicolumn{3}{c}{FPR at $75\%$ TP} \\
  Model & A & B & C & A & B & C & A & B & C \\
  \hline
  EfficientNet-B0  & 0.950 & 0.950 & 0.946 & 0.47 & 0.60 & 0.58 & 0.029 & 0.028 & 0.034 \\
  DenseNet-169     & 0.956 & 0.964 & 0.959 & 0.46 & 0.64 & 0.64 & 0.024 & 0.019 & 0.020 \\
  ResNeXt-50       & 0.916 & 0.876 & 0.877 & 0.38 & 0.47 & 0.47 & 0.040 & 0.052 & 0.057 \\
  RegNetY-016      & 0.927 & 0.923 & 0.923 & 0.34 & 0.43 & 0.43 & 0.067 & 0.067 & 0.064 \\
  DeiT-Tiny        & 0.938 & 0.939 & 0.937 & 0.41 & 0.55 & 0.52 & 0.043 & 0.051 & 0.053 \\
  ConvNeXt-Tiny    & 0.944 & 0.952 & 0.941 & 0.43 & 0.58 & 0.57 & 0.034 & 0.036 & 0.035 \\
  \hline
  Ensemble-1       & 0.960 & 0.962 & 0.958 & 0.47 & 0.63 & 0.61 & 0.028 & 0.025 & 0.026 \\
  Ensemble-2       & 0.960 & 0.966 & 0.958 & 0.50 & 0.65 & 0.64 & 0.025 & 0.019 & 0.021 \\
  Ensemble-3       & 0.962 & 0.965 & 0.959 & 0.46 & 0.61 & 0.61 & 0.025 & 0.020 & 0.021 \\
  \hline
\end{tabular}
\end{table*}

\subsection{Training on Sources Injected before Subtraction}
\label{sec:presub_training}
The classifiers above were trained on sources added to the difference images
after subtraction. Here we test whether training on sources injected before
subtraction gives better classifiers.

We built a new training set in the same way as set-up B. Sources were injected
at random positions into the science images of seven science--template pairs,
and these images were then differenced with \texttt{phrosty}. None of these
pairs shares a frame with the five evaluation pairs. The set contains 1237
positives, chosen to follow the SNR distribution of the original training
positives, and 39{,}444 negatives, selected from the same difference images as
in Sect.~\ref{subsec:negative_samples}, excluding any stamp that contains an
injected source. We split the set 80:10:10 as before and retrained all six
families with the same hyperparameters.

We name each model set by its input images and by when its training sources
were injected. The subscript gives the input images (D for the difference
image; SRD for the science, reference and difference images), and the
superscript says whether the sources were injected before (pre) or after
(post) subtraction. The original classifiers used in
Sects.~\ref{sec:ensemble_performance}--\ref{sec:ladder_snr} are therefore
$M_\mathrm{D}^\mathrm{post}$. We trained two new model sets. $M_\mathrm{D}^\mathrm{pre}$ uses the difference image as input,
like $M_\mathrm{D}^\mathrm{post}$. $M_\mathrm{SRD}^\mathrm{pre}$ uses the science, reference and difference cutouts as three
input channels. $M_\mathrm{SRD}^\mathrm{pre}$ cannot be tested on set-up A, because the sources in A
exist only in the difference images.

Table~\ref{tab:presub_training} compares the three model sets on set-ups B
and C. Retraining improves the purity strongly. For Ensemble-2, $M_\mathrm{D}^\mathrm{pre}$ lowers the
FPR at $75\%$ TP from $0.019$--$0.021$ to $0.006$--$0.007$ and the FPR at
$90\%$ TP from $0.076$--$0.090$ to $0.022$--$0.024$. It raises the TPR at
$\mathrm{FPR}=1\%$ from $0.64$--$0.65$ to $0.82$--$0.83$ and the AUROC from
$0.958$--$0.966$ to $0.988$--$0.989$. All of these changes are significant in
a paired bootstrap. Adding the science and reference images improves the
results further. With $M_\mathrm{SRD}^\mathrm{pre}$, the FPR is $0.002$ at $75\%$ TP and
$0.010$--$0.013$ at $90\%$ TP, and the TPR at $\mathrm{FPR}=1\%$ is
$0.88$--$0.90$, which is $0.06$ higher than with $M_\mathrm{D}^\mathrm{pre}$ (95\% interval
$0.03$--$0.09$). For $M_\mathrm{SRD}^\mathrm{pre}$, Ensemble-1 and Ensemble-3 do slightly better than
Ensemble-2 (FPR at $90\%$ TP of $0.004$--$0.008$ instead of $0.010$--$0.013$),
so the best ensemble should be chosen again whenever the classifiers are
retrained.

Host galaxies do not make the task harder for the retrained models either.
For Ensemble-2, all differences between B and C in
Table~\ref{tab:presub_training} are consistent with zero, also within each
SNR bin. The only exception is $M_\mathrm{SRD}^\mathrm{pre}$ for the brightest $10\%$ of host galaxies
in C. For these sources, its TPR at $\mathrm{FPR}=1\%$ is $0.63$, compared
with $0.90$ in B (95\% interval on the difference $-0.36$ to $-0.16$). For
$M_\mathrm{D}^\mathrm{pre}$, the corresponding values are $0.75$ and $0.83$ (interval $-0.18$ to $0$).
We think this is caused by the way the science and reference cutouts are
scaled. Each cutout is scaled to its own range of pixel values, so a bright
galaxy sets the scale and the faint transient becomes hard to see. A scaling
that keeps faint structure visible next to bright sources, such as an asinh
stretch, may solve this.

These results have three limitations. 
First, the gain is not due to the injection stage alone. $M_\mathrm{D}^\mathrm{pre}$
also outperforms $M_\mathrm{D}^\mathrm{post}$ on set-up A: Ensemble-2 reaches an
AUROC of $0.982$ versus $0.960$, and an FPR at $75\%$ TP of $0.013$ versus
$0.025$ (Table~\ref{tab:presub_training}). Other differences between the two
training sets therefore also contribute.
For example, the new negatives come from the same images as the positives, and one training science image covers part of the evaluation fields, so the same static galaxies appear in both, at different epochs. The latter also applies to the original training set.
Second, the new training set has only about a third as many positives as the original one. Third, each model set was trained only once. These limitations apply to the comparison with $M_\mathrm{D}^\mathrm{post}$. The comparison between
$M_\mathrm{SRD}^\mathrm{pre}$ and $M_\mathrm{D}^\mathrm{pre}$ is cleaner, because both use the same training set and differ only in their input. We therefore recommend the three-channel input, trained on sources injected before subtraction, for the next version of the classifier. It should be trained on a larger set, checked over repeated training runs, and improved for the brightest hosts before it replaces $M_\mathrm{D}^\mathrm{post}$.
\begin{table*}[ht]
\centering
\small
\caption{Classifier performance on set-ups A, B and C for the original models
         $M_\mathrm{D}^\mathrm{post}$ (trained on sources added to the difference images after
         subtraction) and for the two model sets retrained on sources
         injected into the science images before subtraction: $M_\mathrm{D}^\mathrm{pre}$ with the
         difference image as input and $M_\mathrm{SRD}^\mathrm{pre}$ with the science, reference and
         difference images as input. $M_\mathrm{SRD}^\mathrm{pre}$ cannot be evaluated on set-up A,
         where sources are added to the difference images and no science or reference
         images containing them exist. The metrics and samples are as in
         Table~\ref{tab:injection_ladder}, and FPR at $90\%$ TP is the fraction
         of bogus peaks accepted at $90\%$ completeness. Within each set-up, all model sets score the same
         peaks with the same labels. Paired 95\% bootstrap intervals
         ($B=2000$) on the differences between model sets in B and C are given in the
         text.}
\label{tab:presub_training}
\begin{tabular}{llcccccccccccc}
  \hline\hline
  & & \multicolumn{3}{c}{AUROC} & \multicolumn{3}{c}{TPR at FPR $=1\%$} & \multicolumn{3}{c}{FPR at $75\%$ TP} & \multicolumn{3}{c}{FPR at $90\%$ TP} \\
  Ensemble & Models & A & B & C & A & B & C & A & B & C & A & B & C \\
  \hline
  Ensemble-1  & $M_\mathrm{D}^\mathrm{post}$  & 0.960 & 0.962 & 0.958 & 0.47 & 0.63 & 0.61 & 0.028 & 0.025 & 0.026 & 0.088 & 0.097 & 0.088 \\
              & $M_\mathrm{D}^\mathrm{pre}$   & 0.981 & 0.989 & 0.987 & 0.59 & 0.84 & 0.82 & 0.014 & 0.006 & 0.006 & 0.029 & 0.022 & 0.023 \\
              & $M_\mathrm{SRD}^\mathrm{pre}$ & --    & 0.996 & 0.994 & --   & 0.94 & 0.91 & --    & 0.001 & 0.002 & --    & 0.005 & 0.008 \\
  \hline
  Ensemble-2  & $M_\mathrm{D}^\mathrm{post}$  & 0.960 & 0.966 & 0.958 & 0.50 & 0.65 & 0.64 & 0.025 & 0.019 & 0.021 & 0.086 & 0.076 & 0.090 \\
              & $M_\mathrm{D}^\mathrm{pre}$   & 0.982 & 0.989 & 0.988 & 0.60 & 0.83 & 0.82 & 0.013 & 0.006 & 0.007 & 0.029 & 0.022 & 0.024 \\
              & $M_\mathrm{SRD}^\mathrm{pre}$ & --    & 0.991 & 0.993 & --   & 0.90 & 0.88 & --    & 0.002 & 0.002 & --    & 0.010 & 0.013 \\
  \hline
  Ensemble-3  & $M_\mathrm{D}^\mathrm{post}$  & 0.962 & 0.965 & 0.959 & 0.47 & 0.61 & 0.61 & 0.025 & 0.020 & 0.021 & 0.073 & 0.071 & 0.094 \\
              & $M_\mathrm{D}^\mathrm{pre}$   & 0.982 & 0.989 & 0.988 & 0.61 & 0.84 & 0.83 & 0.014 & 0.006 & 0.007 & 0.027 & 0.022 & 0.022 \\
              & $M_\mathrm{SRD}^\mathrm{pre}$ & --    & 0.995 & 0.995 & --   & 0.93 & 0.91 & --    & 0.001 & 0.001 & --    & 0.004 & 0.007 \\
  \hline
\end{tabular}
\end{table*}

\section{Conclusion}
\label{sec:conclusion}

We have presented a fully automated, two-stage pipeline for transient detection in Roman WFI difference images, combining a $3\sigma$ peak finder 
with a heterogeneous ensemble of six CNN and vision-transformer classifiers trained on PSF-injected positives and difference-image peaks as negatives, and
evaluated through injection-recovery experiments on five held-out difference images at $\mathrm{SNR}$ in [3, 10] with three injection set-ups: 2231 simulated transients added on blank sky directly to the difference images after subtraction, as for the training positives; 1005 added at random positions to the science images before subtraction; and 1064 added on host galaxies to the science images before subtraction.

The peak finder is the dominant bottleneck on end-to-end sensitivity, recovering $74.5\%$ of injected transients overall (1661 of 2231) in the
blank-sky test. Completeness rises steeply from ${\sim}32\%$ at $\mathrm{SNR}\sim3$--$4$
to ${\gtrsim}97\%$ above $\mathrm{SNR}\sim8$, but the $25.5\%$ of sources missed at this stage are never presented to the classifier, imposing a hard
ceiling on pipeline completeness that cannot be recovered downstream.

The primary scientific objective is to recover as many TP as possible while minimising FP. Evaluated at fixed recall operating points in the blank-sky test, no single configuration achieves the fewest FP in every regime. Combining families gives the largest gain at high completeness: at the $90\%$ TP recovery point, Ensemble-3 reaches $\mathrm{FP/TP} = 1.15$, about $31\%$ fewer FP than the best individual family, DenseNet-169 ($\mathrm{FP/TP} = 1.7$). At the $75\%$ point, DenseNet-169, Ensemble-3 and Ensemble-2 agree within their uncertainties ($\mathrm{FP/TP} = 0.45$--$0.47$), and at the $50\%$ point Ensemble-2 achieves the lowest ratio ($\mathrm{FP/TP} = 0.28$). The full six-family Ensemble-1 is never the best configuration. With Ensemble-2 at the $75\%$ TP operating point, the pipeline achieves an end-to-end completeness of $55.8\%$ with an $\mathrm{FP/TP}$ ratio of $0.5$, rising to $67.0\%$ completeness at the $90\%$ TP point.

AUROC provides an additional, threshold-independent measure of classifier
discrimination that complements the fixed-threshold FP/TP comparisons above. In the blank-sky test, individual family AUROCs range from $0.916$ (ResNeXt-50) to $0.956$ (DenseNet-169), and all three ensembles exceed every individual family, with AUROC $0.960$ for Ensemble-1 and Ensemble-2 and $0.962$ for Ensemble-3. In five repeated evaluations with independent injection positions, the differences between the ensembles ($\Delta\mathrm{AUROC} = 0.001$--$0.003$) are statistically significant but no larger than the run-to-run evaluation noise ($\sigma \leq 0.004$); no configuration is a clear winner on discrimination alone.

The classifiers were trained only on sources added to the difference images
after subtraction, whereas real transients pass through image subtraction.
To test whether this matters, we also injected sources into the science
images before subtraction, at random positions and on host galaxies. The
classifiers perform at least as well on these sources as on the blank-sky
test. For Ensemble-2, the AUROC is $0.960$ on blank sky, $0.966$ at random
positions and $0.958$ on host galaxies. At the $75\%$ TP operating point, the
false-positive rate is $2.5\%$ on blank sky and $1.9$--$2.1\%$ for the sources
injected before subtraction. Host galaxies therefore add no measurable
difficulty, apart from a marginal loss for the brightest $10\%$ of hosts.

Most individual families are robust to these changes, but not all:
ResNeXt-50 degrades markedly (AUROC $0.916 \to 0.876$), whereas the other
families change by at most ${\sim}0.01$ and DenseNet-169 is the best family in
every test. The full six-family Ensemble-1 is not the best combination,
because it includes the weaker families: at $75\%$ TP its false-positive rate
is $2.5$--$2.8\%$ across the three tests, compared with $1.9$--$2.5\%$ for
Ensemble-2, a significant difference in every test. Thresholds calibrated on
the blank-sky test also transfer well: applied unchanged, the Ensemble-2
thresholds for $90\%$, $75\%$ and $50\%$ TP still recover $88$--$90\%$,
$71$--$73\%$ and $43$--$44\%$ of the sources injected before subtraction, at a
lower false-positive rate than on blank sky. With eight networks instead of
24, Ensemble-2 is also three times cheaper to run. We therefore recommend
Ensemble-2 for deployment.

Retraining the classifiers on sources injected into the science images before subtraction improves the purity substantially. For Ensemble-2, the false-positive rate at $75\%$ TP falls from $1.9$--$2.1\%$ to $0.6$--$0.7\%$ with the difference image as input ($M_\mathrm{D}^\mathrm{pre}$), and to $0.2\%$ when the science and reference images are added as input channels ($M_\mathrm{SRD}^\mathrm{pre}$), while the fraction of transients retained at a false-positive rate of $1\%$ rises from $64$--$65\%$ to $82$--$83\%$ and $88$--$90\%$, respectively. Part of this gain reflects other differences between the training sets, the new training set is smaller, and each configuration was trained only once. We therefore recommend the three-channel input with sources injected before subtraction for the next version of the classifier, trained on a larger set, checked over repeated training runs, and improved for the brightest hosts.

Together, these results establish that an ensemble of complementary architectures is an effective
and practical foundation for automated transient detection in Roman difference images, and that classifiers trained on sources added to the difference images carry over to sources that have passed through image subtraction. Future work will extend evaluation to real Roman commissioning data and broaden the training set to include diverse transient morphologies and host-galaxy environments. Most importantly, a larger training set of transients injected into the science images before image subtraction, with the science and reference images as additional input and repeated training runs, is the most promising way to improve the purity, as our retraining tests show. In particular, cosmic rays are expected to be a major source of contamination for Roman, unlike for ground-based surveys, and our current training set does not include cosmic-ray examples in the negative class; once such examples become available, adding them to the negative class is a promising way to improve performance further. Despite these limitations, the ensemble framework presented
here provides a strong and flexible foundation for the Roman transient detection
pipeline.

\begin{acknowledgments}
Funding for the Roman Supernova Project Infrastructure Team has been provided by NASA under contract 80NSSC24M0023. This research used resources of the National Energy Research Scientific Computing Center, which is supported by the Office of Science of the U.S. Department of Energy using award number HEP-ERCAP32751.
RH acknowledges that the material is based upon work supported by NASA under award number 80GSFC24M0006.
\end{acknowledgments}

\begin{contribution}

BCN led the analysis and wrote the manuscript. PLK obtained funding, supervised the project, and edited the manuscript. All other authors contributed to the interpretation of results and provided feedback on the manuscript.

\end{contribution}

\facilities{NERSC}

\software{Python,
          phrosty \citep{aldoroty2025phrosty},
          SFFT \citep{hu2022image, SFFT2},
          PyTorch \citep{paszke2019pytorch},
          timm \citep{wightman2026pytorch},
          Optuna \citep{akiba2019optuna},
          Astropy \citep{astropy2013astropy},
          NumPy \citep{5725236},
          SciPy \citep{virtanen2020scipy},
          Matplotlib \citep{hunter2007matplotlib}
          }

\appendix
\section{Hard-Negative Extraction Details}\label{app:hard_negatives}

This appendix describes the full peak-detection and filtering pipeline used to extract the hard-negative cutouts summarized in Sect.~\ref{subsec:negative_samples}. The same procedure provides the candidate peaks in the injection-recovery tests (Sect.~\ref{sec:Results}).

\subsection{Background estimation}
Each difference image was first normalised with a z-scale stretch and clipped to $[0,1]$, and all detection steps below operate on this normalised image. The background level was estimated by iterative 
$3\sigma$ clipping. Pixels deviating by more than $3\sigma$ from the 
current mean were removed, and the process repeated until no further pixels 
were rejected, for at most five iterations. This yields a robust estimate of the background that is 
largely unaffected by bright sources or transients.

\subsection{Peak detection}
Candidate peaks were identified as local maxima exceeding $3\sigma$ above 
the estimated background. Each peak was detected within a square search 
footprint of side
\begin{equation}\label{eq:footprint}
s = \max\!\bigl(3,\; \min(7,\; \lfloor d_\mathrm{min}/3 \rfloor)\bigr) \;\text{pixels},
\end{equation}
where $d_\mathrm{min} = 16$ pixels is the minimum allowed separation between 
sources, giving a fixed footprint of $5\times5$ pixels. At most the 5000 brightest peaks were kept per image. All evaluation images reach this limit, so the effective detection threshold is $3.2$--$4.2\sigma$, depending on the image.

\subsection{Position refinement}
Each detected peak was refined to sub-pixel accuracy using intensity-weighted 
centroiding. A local background was estimated from the 10th percentile of 
pixel values within an $11\times11$ pixel box around the peak and subtracted before 
computing the centroid, reducing the influence of nearby faint emission on 
the position estimate.

\subsection{Duplicate rejection}
Candidate peaks that fell too close together were removed using a 
minimum separation of $d_\mathrm{min} = 16$ pixels, with candidates 
processed in order of decreasing brightness. The separation was reduced by a 
factor of $0.8$ when both candidates had a centroid quality, 
$(I_\mathrm{peak}-\bar{I})/I_\mathrm{peak}$ within the centroiding box, 
exceeding $0.8$. This allows closely spaced but genuinely distinct sources 
to be retained. Candidates within 32 pixels of the image edge were also 
discarded to avoid incomplete cutouts.

\section{Missed High-Significance Injections}
\label{app:missed_snr910}

\begin{figure}[ht]
    \centering
    \includegraphics[width=\columnwidth]{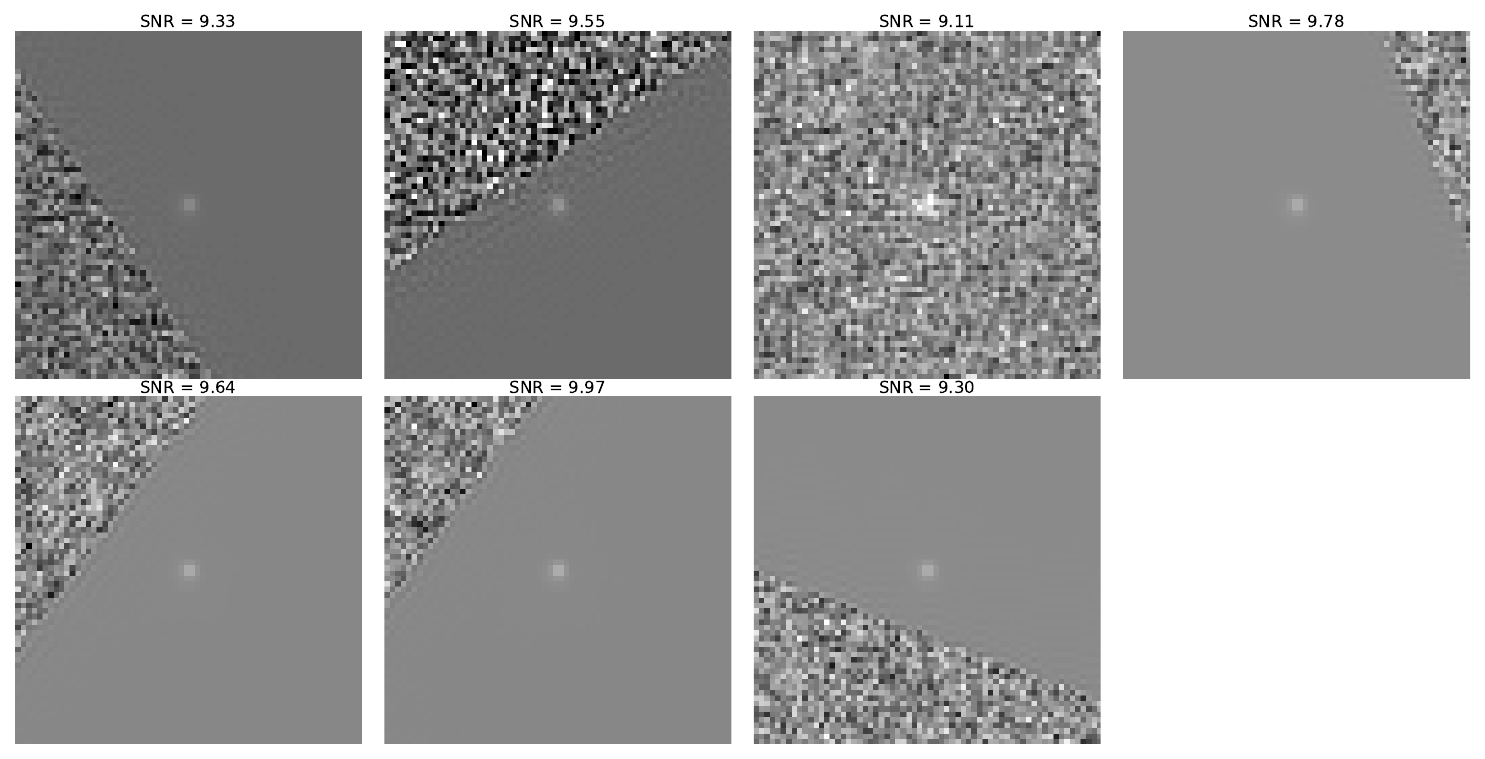}
    \caption{%
    The seven injections with achieved $\mathrm{SNR}=9$--$10$ that were missed by the $3\sigma$ peak finder, out of 276 injections in that SNR bin (269 recovered). Each panel shows a $64\times64$ pixel cutout annotated with its achieved SNR. In six of the seven panels the source falls just outside the valid subtraction footprint: the smooth area around the source lies outside
    the footprint, and the textured region is the noisy valid difference image.
    }
    \label{fig:missed_snr910}
\end{figure}

Sect.~\ref{sec:Results} notes that a small number of injections with achieved $\mathrm{SNR}=9$--$10$ are missed by the peak finder.
Fig.~\ref{fig:missed_snr910} shows cutouts of all seven such sources across the five test difference images. In six of the seven cases the injected point source falls just outside the valid image-subtraction footprint, in a flat region that contains no difference-image data and borders the noisy valid region. The peak finder does not recover sources placed there, independent of their nominal aperture-photometry SNR. The remaining source lies inside the
footprint, in a region of high pixel-to-pixel noise.

\bibliography{ms}{}
\bibliographystyle{aasjournalv7}

\end{document}